\documentclass[acmsmall,nonacm]{acmart}

\usepackage{booktabs}
\usepackage{multirow}
\usepackage{booktabs} 
\usepackage{tabularx} 
\usepackage{array}    
\usepackage{float}
\usepackage[table]{xcolor} 

\definecolor{retained}{HTML}{E6E2DE}
\AtBeginDocument{%
  }

\setcopyright{acmlicensed}
\copyrightyear{2026}
\acmYear{2026}
\acmDOI{XXXXXXX.XXXXXXX}
\acmISBN{XXX XXX}

\usepackage{xcolor}

\definecolor{darkgreen}{rgb}{0.05,0.5,0.05}
\definecolor{denim}{rgb}{0.08, 0.38, 0.74}
\definecolor{darkviolet}{rgb}{0.58, 0.0, 0.83}
\definecolor{crimson}{RGB}{220, 20, 60}     
\definecolor{dodgerblue}{RGB}{30, 144, 255}  
\definecolor{forestgreen}{RGB}{34, 139, 34}    
\definecolor{darkorange}{RGB}{255, 140, 0} 
\definecolor{teal}{RGB}{0, 128, 128} 
\definecolor{indigo}{RGB}{75, 0, 130}

\begin{document}


\title[It Speaks Like Me, but Can It Speak for Me?]{It Speaks Like Me, but Can It Speak for Me? Curating Mimetic Agents for Delegated Workplace Communication}


\author{Portia Wang}
\affiliation{%
  \institution{Stanford University}
  \city{Stanford, California}
  \country{USA}}
\email{portiaw@stanford.edu}
\orcid{0000-0003-1704-5718}

\author{Dan Marshall}
\affiliation{%
  \institution{Microsoft Research}
  \city{Redmond, Washington}
  \country{USA}}
\email{Dan.Marshall@microsoft.com}
\orcid{0009-0009-6592-3926}

\author{Amy Karlson}
\affiliation{%
  \institution{Microsoft Research}
  \city{Redmond, Washington}
  \country{USA}}
\email{v-amykarlson@microsoft.com}
\orcid{0000-0001-8934-7761}

\author{Ghada El Kawas}
\affiliation{%
\institution{University of Illinois Urbana-Champaign}
  \city{Urbana, IL}
  \country{USA}}
\email{elkawas2@illinois.edu}
\orcid{}

\author{Alaysia Brown}
\affiliation{%
\institution{University of Illinois Urbana-Champaign}
  \city{Urbana, IL}
  \country{USA}}
\email{ambrown@illinois.edu}
\orcid{}

\author{Edward Cutrell}
\affiliation{%
  \institution{Microsoft Research}
  \city{Redmond, Washington}
  \country{USA}}
\email{cutrell@gmail.com}
\orcid{0000-0002-9053-6057}

\author{Denae Ford}
\affiliation{%
  \institution{Microsoft Research}
  \city{Redmond, Washington}
  \country{USA}}
\email{denae@microsoft.com}
\orcid{0000-0003-0654-4335}


\begin{abstract}


AI agents are increasingly able to emulate individuals, offering new ways to communicate with others and reflect on oneself. Realizing this vision hinges on understanding how people perceive mimetic agents built to represent them: whether they feel accurately represented, sense the agent as an extension of themselves, and are willing to be represented by it. In this work, we explored how users come to perceive their mimetic agents through auditing hypothetical social responses generated by their agents. We conducted a within-subjects study (N=34) in which participants curated mimetic agents built from their workplace data, either by editing the agent profile or providing feedback on agent-generated messages. Both approaches increased perceived speech accuracy, while curation through message-level feedback yielded higher alignment than profile editing and was rated easier to use. Relative to pre-curation, acceptance increased significantly less than perceived speech accuracy under either approach, suggesting that making an agent sound like oneself is distinct from being willing to be represented by it. Situation type also mattered: participants were least comfortable delegating conflict and self-advocacy situations. We also report an exploratory questionnaire on mimetic agent perception and outline implications for building agents that users can recognize as representations of themselves.

\end{abstract}

\ccsdesc[500]{Human-centered computing~User studies}
\ccsdesc[500]{Human-centered computing~Empirical studies in HCI}
\ccsdesc[500]{Human-centered computing~Text input}
\ccsdesc[500]{Human-centered computing~Empirical studies in collaborative and social computing}
\keywords{Mimetic Agent, Agent Curation, User Study, Workplace Data}


\maketitle

\section{Introduction}

\begin{figure*}[t]
 \centering 
\includegraphics[width=0.98\textwidth,keepaspectratio]{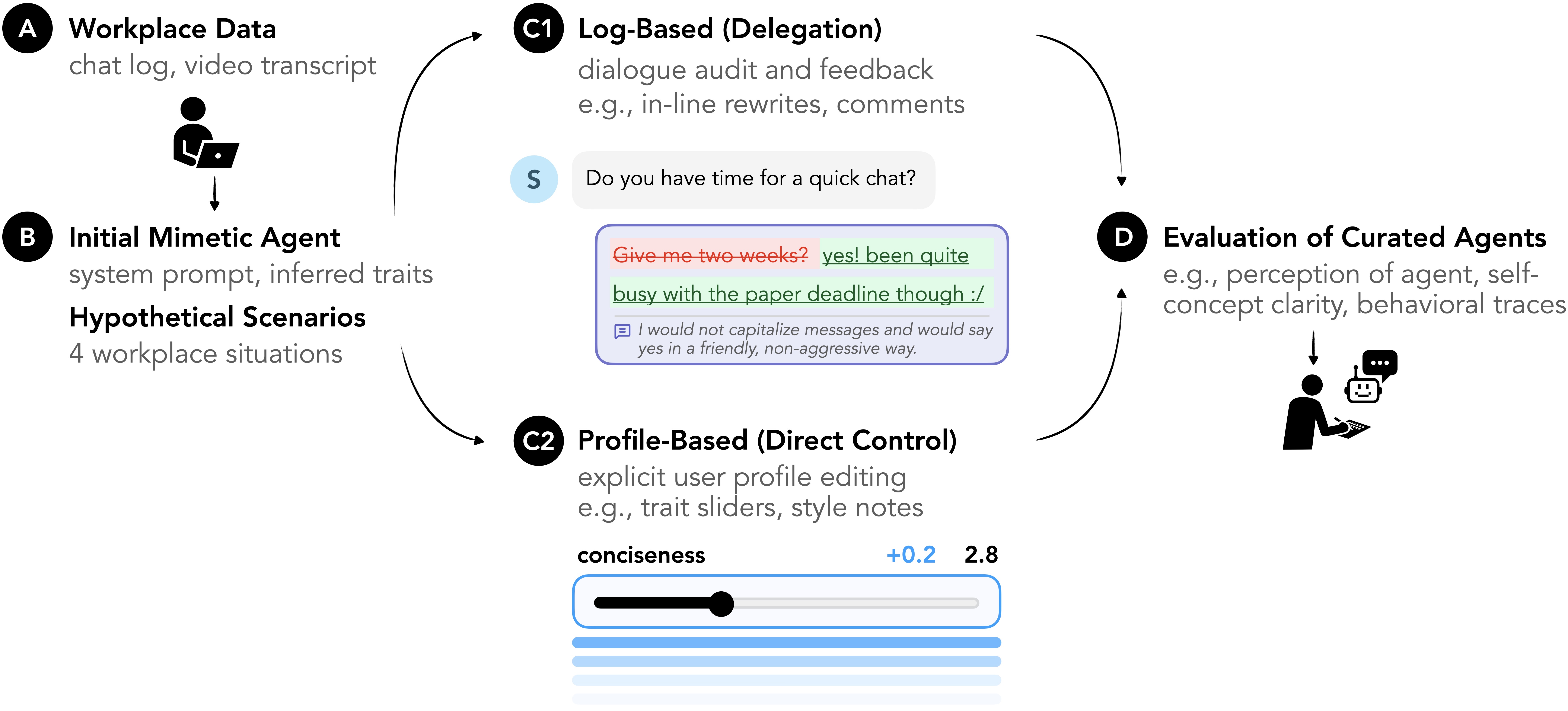}
 \caption{Overview of Mimetic Agent Inception, Curation, and Evaluation. (A) Workplace data are extracted and parsed. (B) The system initializes a mimetic agent system prompt alongside four hypothetical workplace scenarios. (C) Users curate their agent through log- and profile-based approaches. (D) Curated agents are evaluated through a user study (N=34) on agent perception, self-concept clarity, and behavioral traces.}
 \label{fig: overview}
\end{figure*}

Increasingly, people interface with large language models (LLMs) in their daily lives, ranging from chatbots that answer questions \cite{dam2024, neumann2024}, coding agents that debug software programs \cite{wang2025,li2025codingagents}, and more broadly productivity assistants embedded in day-to-day workflows \cite{mohamed2025,liu2023}. Across these settings, the LLM functions as tools the user directs, or a collaborator to think alongside with. The user remains present, in-the-loop, fully auditing the outputs generated from self-contained environments. An emerging category of LLM-based systems inverts this dynamic: rather than working with a person, the agent stands in for them.

In this work, we explore the \emph{mimetic agent}, an agent that represents an individual in digital social scenarios \cite{shang2026, tanprasert2025}. These agents hold many possibilities, from generating responses to social settings an individual cannot attend synchronously, to enabling self-reflection for people by allowing them to converse with a digital version of themselves \cite{lee2023}. Representing a person is a categorically different endeavor from assisting one: it raises questions not only of interaction quality, but of whether the output is recognizably theirs, and the mimetic agent an extension of themselves.

Consider the following scenario. A researcher is pitching their study in a high-stakes meeting that requires their undivided attention. Concurrently, a workplace chat begins conversing on action items for an imminent paper revision deadline. It hits a stalling point on whether the absent researcher can take on additional interviews originally assigned to a different colleague. Luckily, the researcher had a mimetic agent, a system trained on their past workplace conversations to respond on their behalf. It acknowledges the request and politely declines. Reading the thread hours later, the researcher concurs with the decision, though something about the agent's response feels strange: run-on sentences, capitalization, no emoji. For a message to a team the researcher worked with for years, they would have softened it, perhaps a joke about their calendar, all lowercase, and a crying emoji to close. Essentially, the agent got the decision right, yet its delivery was off. In this possible future where individuals delegate social interactions to mimetic agents, how do users perceive their own agents, and how can we assess these dynamics?

Our work begins to answer this question through a system for building and curating mimetic agents. Using our system, mimetic agents are first created using a user's workplace data. Grounded in the Theory of the Extended Self \cite{belk1989, belk1988, belk2016}, the curation of mimetic agents occurs through (1) direct editing of the agent profile or (2) feedback to generated messages in hypothetical scenarios. We conducted a within-subject user study within a large organization examining how the two curation approaches influence the perception of one's mimetic agent. 

Concretely, we make three contributions. First, we present a system for creating mimetic agents from workplace data and shaping them through two curation approaches. Second, through a within-subjects study (N=34), we provide empirical evidence of how these approaches shape users' perceptions of their own agents, including perceived accuracy, alignment, acceptance, and self-extension, and how users experience each approach. To support this, we developed an exploratory questionnaire on mimetic agent perception (MAPQ), whose preliminary structure suggests these perceptions are separable. Third, we outline implications for building agents that users can shape and recognize as representations of themselves.

\section{Background \& Related Work}
\subsection{Building and Evaluating Mimetic Agents}

\begin{table*}[t] 
    \centering 
    \footnotesize 
    \setlength{\tabcolsep}{3.5pt} 
    \renewcommand{\arraystretch}{1.05}
    \caption{Overview of Research Questions.} 
    \label{tab:RQs} 
    \begin{tabularx}{\textwidth}{>{\raggedright\arraybackslash}p{3.8cm} X} 
    \toprule 
    \textbf{Research Question} & \textbf{Description} \\ 
    \midrule 
    \textbf{1. Curation Approaches} &
    \hangindent=1.8em \hangafter=1 (1a) How do curation approaches shape users' perceptions of their mimetic agent?\\ 
    & \hangindent=1.8em \hangafter=1 (1b) How do curation approaches influence perceptions of control, effectiveness, and ease of use?\\

    \multirow{2}{3.8cm}{\textbf{2. Understanding Perception of Mimetic Agents}} &
    \hangindent=1.8em \hangafter=1 (2a) What preliminary dimensions characterize users' perceptions of their own mimetic agent, and how do they relate to one another?\\ 
    & \hangindent=1.8em \hangafter=1 (2b) How do contextual characteristics relate to user comfort with mimetic agents?\\
    & \hangindent=1.8em \hangafter=1 (2c) How are self-report perceptions of mimetic agents related to user's behavioral traces and open-ended responses in reflecting on these agents?\\
    
    \multirow{2}{3.6cm}{\textbf{3. Curation and Perception of the Self}} &
    \hangindent=1.8em \hangafter=1 (3a) How do profile- and log-based curation influence self-concept clarity?\\ 
    & \hangindent=1.8em \hangafter=1 (3b) How are interaction traces related to self-concept clarity? \\
    \bottomrule 
    \end{tabularx} 
\end{table*}

Researchers have studied agentic representations of individuals. One body of work does so through embodied avatars with nonverbal and voice capabilities, or Dittos, exploring deployments in real-world spaces through life-sized projection screens \cite{lee2025}, and video conferencing in workplace \cite{leong2024} and inter-generational settings \cite{tanprasert2025}. Individuals who interacted with Dittos, compared to delegates that did not resemble the absent user, reported greater satisfaction, presence, and trust \cite{leong2024}. Tanprasert et al. \cite{tanprasert2025} highlighted the possibility of using Dittos as an emotional proxy and temporal bridge. Scholars have also cautioned against the risks of introducing AI clones into our social sphere, noting identity fragmentation, loss of authenticity, and altered interpersonal dynamics \cite{lee2023,liu2026}. Because this line of work remains nascent, empirical research largely relied on Wizard-of-Oz and qualitative paradigms. 

Recent advancements in large-language models (LLMs) enable more practical and scalable creation of mimetic agents. Shang et al. \cite{shang2026} exemplify this with ASPECT, an automated pipeline that processes an individual's workplace data into compact profile prompts. In an evaluation of single-turn responses to hypothetical workplace scenarios, responses generated by their inferred profiles were preferred over those generated from generic GPT models or those based on self-reported communication styles. 

Mimetic agents also extend research on AI-mediated communication (AI-MC), in which AI systems modify, augment, or generate messages on a communicator's behalf \cite{hancock2020}. This work shows that AI reshapes how messages and their senders are perceived. Suspected AI authorship lowered the perceived trustworthiness of online self-descriptions \cite{jakesch2019}, AI absorbed part of the blame when mediated conversations went poorly \cite{hohenstein2020}, and people perceived as relying on algorithmic reply suggestions were evaluated more negatively \cite{hohenstein2023}. While this research has largely examined AI assisting a communicator who remains present, mimetic agents generate communication for an absent one, raising the stakes both of accuracy and of the user's sense that the representation is their own.

Yet, gaps remain in our understanding of such agents. For instance, audits of single-turn responses overlook the complexities of social interactions, while preference ratings fail to reflect constructs like trust and social appropriateness. Perhaps most importantly, past works have largely focused on how people evaluate others' mimetic agents \cite{leong2024}, leaving perceptions of one's own mimetic agent underexplored. As technical feasibility alone does not necessitate adoption of AI clones \cite{lee2023}, we posit that adoption will depend on whether individuals perceive a mimetic agent as a suitable representation and extension of themselves. We therefore contribute a quantitative account for how users perceive their own mimetic agent in multi-turn social situations through curation. Table \ref{tab:RQs} provides an overview of our research questions, which we motivate next.

\subsection{Theoretical Background of Curating Mimetic Agents}
Two bodies of work contextualize our approach to curation. The first is the works of Belk \cite{belk1988, belk1989, belk2016}, which examine how the sense of self can be extended through physical and digital artifacts. His theory of extended self identifies four routes to self-extension: control, creation, knowledge, and contamination. When an individual exercises control over or participates in the artifact creation, their sense of self-extension grows. Knowledge of an artifact's inner workings, along with growing proximity and temporal habituation (i.e., contamination) constitute the remaining pathways. We posit that these routes shape self-extension toward mimetic agents, and designed a study protocol to operationalize them, in which a user continuously curates a mimetic agent and observes its behavior in hypothetical social scenarios. Through iterative curation, users gain familiarity and exposure to the agent's behavioral tendencies (i.e., contamination), actively shape and iterate on them (i.e., creation, control), and construct a mental model of how their agent reacts (i.e., knowledge). 

We further ground our curation approaches in the seminal debate between direct manipulation and delegation to intelligent agents \cite{maes1997, shneiderman1997}. Shneiderman posed that systems should make the object of control visible and the consequences of each action immediate and predictable. Maes countered that users are better served by delegating to agents that infer intent from observed behavior, trading transparency for reduced articulation effort. The same tension appears in practices such as end-user programming, which weighed systems that ask users to state a procedure explicitly against those that ask them to demonstrate and leave to the system to generalize \cite{cypher1993, lau2009, zamfirescu2023}. 
We consider curation of the mimetic agent through this tension, with our two approaches sitting on either side of it (see Figure \ref{fig: overview} for overview of the approaches).

\emph{Profile-based curation} offers direct manipulation to the agent's representation. The agent profile is presented through the interface and user edits are directly reflected in the system prompt. Transparency is foregrounded and users are expected to formalize their self-concept into explicit instructions. \emph{Log-based curation} emphasizes delegation. The profile is hidden; users see the agent's situated behavior and shape it by rewriting messages and commenting on specific turns and scenarios, while an inference layer translates that feedback into profile changes. Users do not see what was changed and cannot verify that their intentions are reflected during inference. 


The approaches further engage with different routes of self-extension \cite{belk1988}. Profile-based curation centers knowledge of and control over the inner workings of the agent, while log-based curation grounds creation through repeated exposure to the agent’s situated behavior. They also place different demands on users: profile-based curation asks users to explicitly articulate their communication style, while log-based curation asks them to recognize when the agent departs from it. This distinction matters because people often struggle to express preferences in abstract terms \cite{pommeranz2012, zamfirescu2023}, and prior work found that profiles inferred from behavioral data outperformed self-reported communication styles \cite{shang2026}. Finally, while transparency has been shown to shape trust in intelligent systems \cite{kizilcec2016, eiband2018}, it remains unclear whether exposing users to an explicit model of themselves fosters or undermines their identification with it. Comparing the approaches asks which basis for curation more readily supports self-extension and, more broadly, positive perceptions of one’s mimetic agent. We do not view the approaches as mutually exclusive: situated feedback may better correct how an agent handles a particular exchange, while profile editing may better capture principles that carry across interactions. Characterizing what each contributes informs how future systems can effectively combine them.

\begin{itemize}
    \item \textbf{RQ1a Curation Approaches}: How do profile- and log-based curation differentially shape user's perception of their mimetic agent?
\end{itemize}

To probe the possible mechanisms underlying differences in agent perception, we ask how users perceive the curation process.

\begin{itemize}
    \item \textbf{RQ1b Curation Approaches}: How do profile- and log-based curation differentially influence one's sense of control, effectiveness, and ease of use?
\end{itemize}

\subsection{Measuring the Perception of Social Agents}

Existing scales offer guidance on measuring perceptions of mimetic agents. However, current instruments assess systems as tools rather than proxies of users, causing many of their assumptions to fail in our context. For example, questionnaire items on willingness-to-use typically measure adoption without accounting for situational stakes or levels of autonomy \cite{chang2012, venkatesh2003, williams2015}. Yet, a user might delegate scheduling decisions while refusing to do so for conflict resolution; they may be comfortable allowing an agent to draft responses while rejecting autonomous deployment. Similar limitations arise when measuring avatar self-presence in VR \cite{deveaux2024, gonzalez2018}, as items are often ill-suited to capture asynchronous interactions (e.g., ``It felt like I could control the virtual body as if it was my own body'' \cite{gonzalez2018}).
As a first step towards characterizing the underlying dimensions of this perception, we therefore developed the mimetic agent perception questionnaire (MAPQ) as an exploratory instrument.


\begin{figure*}[t]
 \centering 
 \includegraphics[width=\textwidth,keepaspectratio]{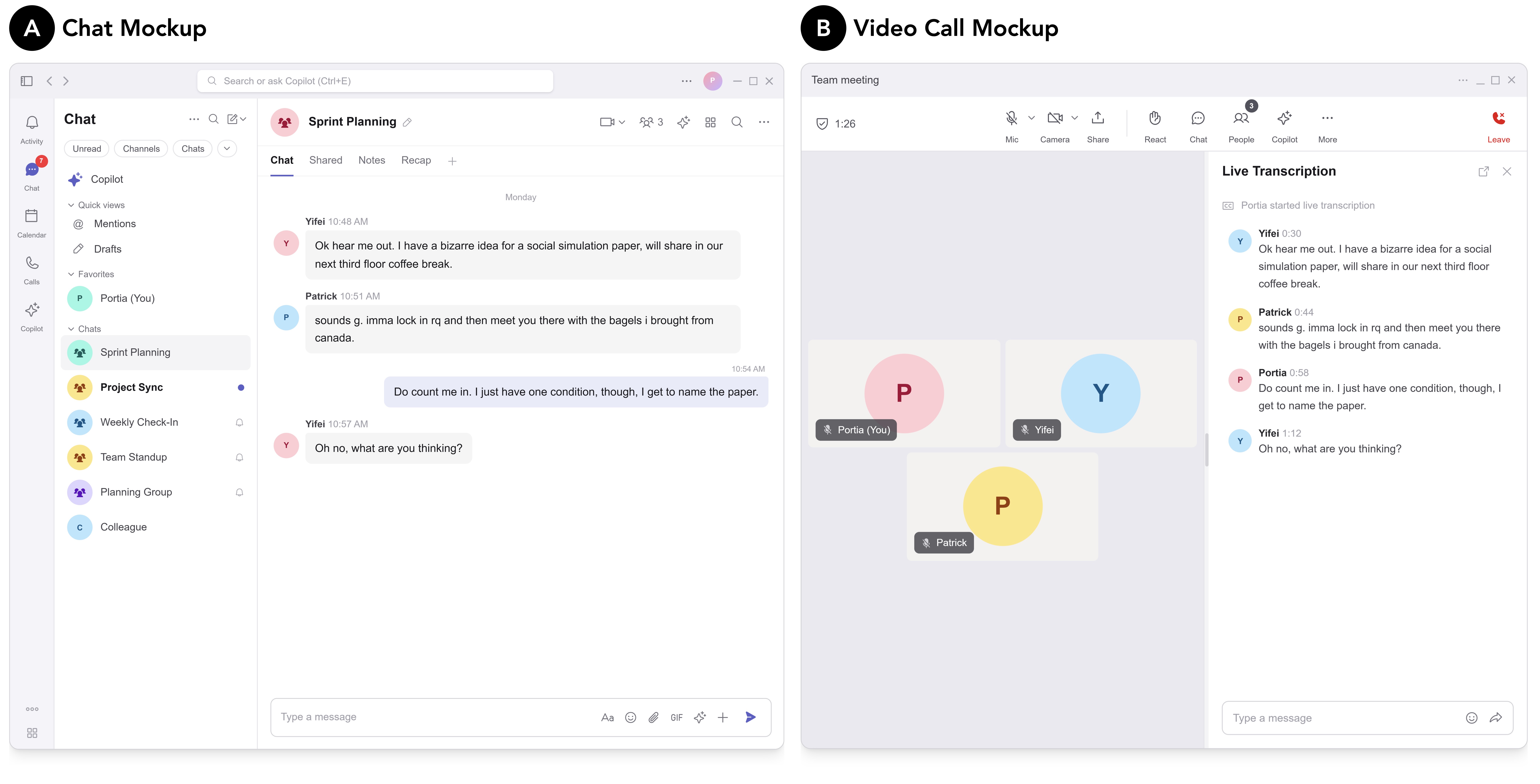}
 \caption{User Interface Screenshots of Chat and Video Call for a Toy Scenario. Profile circles display conversants' initials, and names appear beside message timestamps.}
 \label{fig: mockups}
\end{figure*}

\begin{itemize}
    \item \textbf{RQ2a Understanding Perception of Mimetic Agents}: What preliminary dimensions characterize users' perceptions of their own mimetic agent, and how do they relate to one another?
\end{itemize}

Our work examines mimetic agents through hypothetical workplace scenarios. Because social responses are context-dependent, evaluations of mimetic agents may vary across situations. For example, individuals may feel differently about delegating meeting coordination versus interpersonal conflicts. Prior research indeed suggests that task and scenario characteristics shape both agent performance and user perceptions \cite{lee2023, styles2024}. To account for these contextual influences, we employ stimulus sampling \cite{cummings2022,wells1999}, drawing on a diverse set of workplace scenarios (Section \ref{sec: initial mimetic agent creation}). This approach (1) improves generalizability by sampling interactions that vary in modality (i.e., chat, video call), group size, and task characteristics, (2) enables evaluation on unseen scenarios beyond those used for curation, and (3) allows us to examine how contextual factors shape comfort with agent deployment.

The modality of the communication interaction warrants particular attention. Chat and video calls are two dominant channels of workplace communication, and prior work on mimetic agents has largely developed along each separately \cite{leong2024,shang2026}. The two channels likely carry different norms of self-presentation: text is asynchronous and editable, allowing more deliberate impression management \cite{walther2007}, whereas speech is synchronous and more dynamic, and interactions in each are experienced differently \cite{fernandez2025, kumar2021}. 
Whether perceptions of a mimetic agent hold across these channels remains an open question.



\begin{itemize}
    \item \textbf{RQ2b Understanding Perception of Mimetic Agents}: How do contextual characteristics (i.e., modality, group size, situation type) relate to user comfort with mimetic agents?
\end{itemize}

A prevalent way for grounding self-report measures is to relate them to behavioral traces and qualitative reflections. Digital interaction patterns reflect how individuals perceive virtual artifacts and social others. For example, deletion during design tasks positively correlate with both implementation quality \cite{han2025} and group closeness \cite{wang2026b}, while linguistic patterns reflect psychological outcomes such as presence and group cohesion \cite{tausczik2010, boyd2022, deveaux2023, wang2026}. In AI-assisted contexts, suggestion acceptance rate positively predicted perceived productivity \cite{ziegler2024}, while the degrees of editing and influence are linked to ownership of AI-assisted writing \cite{draxler2024,lee2022}. To establish a holistic account of how users perceive mimetic agents, we contextualize subjective ratings with interaction behaviors and open-ended reflections.

\begin{itemize}
    \item \textbf{RQ2c Understanding Perception of Mimetic Agents}: How are self-report perceptions of mimetic agents related to user's behavioral traces and open-ended responses in reflecting on these agents?
\end{itemize}

\subsection{Interactions with Agents as a Pathway to Self-Reflection and Changes in Identity}

Digital systems can be used for identity construction and self-reflection. Soh et al. \cite{soh2024} describe four mechanisms through which digital identity develops. In particular, manipulation, the act of altering digital artifacts and environments, creates a reciprocal loop that influences self-concept. While work linking conversational agents to self-perception has predominantly examined chatbots as distinct, external entities \cite{lee2020,arakawa2024, li2025selfreflection, park2025}, research increasingly leverages AI to construct digital self-representations that shape self-perception. For example, conversing with an AI-generated ``future self'' reduced anxiety and heightened future self-continuity compared to a control condition \cite{pataranutaporn2024}, while presenting users with AI-inferred communication traits encouraged self-assessment calibration \cite{shang2026}.

That said, research on agents as self-representations has primarily evaluated fixed digital representations of the self \cite{shang2026, pataranutaporn2024}. Our work builds on these works by focusing on how actively shaping mimetic agents may influence self-concept through examining self-concept clarity, defined as the degree to which one's self-beliefs are clearly defined, stable, and internally consistent \cite{campbell1996}. Because findings on digital technology and self-concept clarity are mixed and context-dependent \cite{petre2021,yang2022,fullwood2016}, how curating a mimetic agent relates to self-concept clarity remains an open question.

\begin{itemize}
    \item \textbf{RQ3a Curation and Perception of the Self}: How do profile- and log-based curation influence self-concept clarity?
\end{itemize}

We supplement this understanding using behavioral traces. 

\begin{itemize}
    \item \textbf{RQ3b Curation and Perception of the Self}: How are interaction traces related to self-concept clarity?
\end{itemize}

\section{System Design}

\begin{figure}[t]
 \centering 
\includegraphics[width=0.65\textwidth,keepaspectratio]{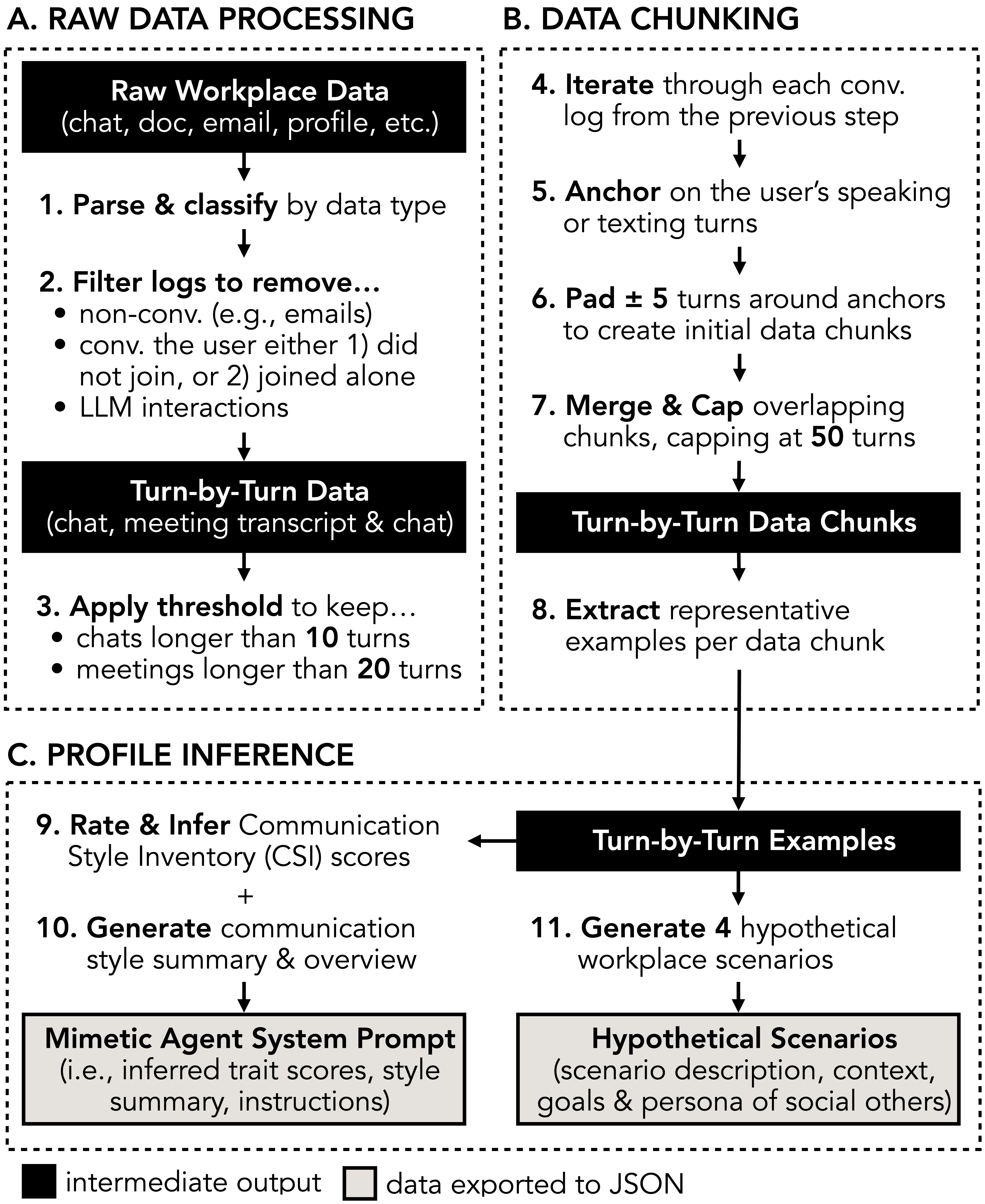}
 \caption{System Workflow for Generating Initial Mimetic Agent System Prompt and Hypothetical Workplace Scenarios. Conv.=Conversation.}
 \label{fig: pre-study system design}
\end{figure}

\subsection{Initial Mimetic Agent Creation}
\label{sec: initial mimetic agent creation}
Our system first constructs an initial mimetic agent from the user's workplace data. We adapted the inference pipeline of \cite{shang2026}, whose evaluation found that inferred profiles moderately agreed with self-assessments (within-person mean $\rho$=.39, dimension-level $\rho$ up to .72), comparable to prior text-based trait inference using LLMs \cite{peters2024}. As \cite{shang2026} identified systematic biases (e.g., over-rating preciseness), we treat initial agents as imperfect starting points that curation is designed to refine. Our contribution lies not in this initial inference but in the curation layer built on top of it. Each participant curated the same initial profile in both conditions, so differences between approaches are not associated with initial agent quality. Our system consists of three parts (Figure \ref{fig: pre-study system design}): raw data processing, data chunking, and profile inference. 

For raw data processing (Figure \ref{fig: pre-study system design}A), the system downloads the workplace data onto the user's local set-up, which includes a summary of the user's profile (e.g., name), chat-logs of dyadic and group chats, video transcripts, and email. In practice, we extract each user's communication data within a three-month window. This window size allows us to model a user's current communication style, accounting for the possibilities that their communication style and work may have shifted over time. 
With the raw data extracted, our system then parses the data by type, keeping only chat-logs of dyadic and group chats, which also includes text chats that co-occurred with video calls, and video call transcripts. The logs are then filtered to remove non-conversations such as emails, conversations that the user joined alone or did not participate in, and LLM interactions. LLM interactions are dropped as people tend to communicate with each other differently than they do with LLMs \cite{zhang2025}.

We then formatted the logs into turn-by-turn data, dropping chats shorter than 10 turns and meeting transcripts shorter than 20. These thresholds reflect the relational nature of the traits used to compose the initial agent profiles, which emerge in how individuals respond to others as an exchange unfolds \cite{devries2013}. In pilot testing, short conversations consisted largely of brief acknowledgments and scheduling pings, exchanges that are central to coordination but reveal little about how a person differentially engages with others \cite{isaacs2002, nardi2000}. Linguistic analyses similarly exclude short speaking turns, as stylistic inferences drawn from them tend to be unreliable \cite{deveaux2023, ireland2014}. The 10-turn threshold also aligns with our chunking procedure, which pads five turns around each user turn so that the messages are analyzed in context. Meetings received a higher threshold as backchanneling and transcription segmentation split spoken talk into shorter, more fragmented turns. Because the thresholds filter conversations rather than messages, users’ brief replies within longer exchanges were retained. This yielded 1.79k conversations and 292.43k turns collected across all participants, an average of 52.76 conversations and 8.60k turns per participant.


The second step is data chunking (Figure \ref{fig: pre-study system design}B). Using the turn-by-turn data, we first anchor conversation logs based on each of the user's speaking or texting turns. We then pad 5 turns near these anchors to create initial data chunks, finally merging overlapping chunks while capping the size of each chunk to 50 turns. This resulted in 168.52k conversation turns and 7.41k chunks being analyzed, averaging 4.96k turns and 217.97 chunks per participant. Our chunking process, similar in motivation to \cite{merola2025}, discretizes the user's data logs, while retaining the context surrounding the user's speaking and texting instances. Then, we extract turn-by-turn examples from the chunks that are representative of the user's communication style using OpenAI's GPT 5.6 Sol model (see Appendix for prompt).

\begin{table}[t]
\centering
\small
\setlength{\tabcolsep}{2pt}
\renewcommand{\arraystretch}{1} 
\begin{tabularx}{0.65\textwidth}{ 
    >{\raggedright\arraybackslash}p{2.3cm} 
    >{\raggedright\arraybackslash}X 
    >{\raggedright\arraybackslash}X 
    }
\toprule
 & \textbf{Log-based} & \textbf{Profile-based} \\
\midrule
What user edits & The \textbf{conversation}: inline rewrites, per- message comment, scenario comment & Their \textbf{profile}: 23 facet sliders, style summary, scenario actions \\
\hline
Can user edit the conversation? & \textbf{Yes.} mimetic agent's messages only & \textbf{No.} read-only reference \\
\hline
Model in the loop? & \textbf{Yes.} A model infers profile changes from user feedback using three model calls & \textbf{Partially.} User edits are written verbatim into the system prompt with the exception of suggested rewrites\\
\bottomrule
\end{tabularx}
\caption{Summary of Curation Approaches.}
\label{tab: curation comparisons}
\end{table}

\begin{figure*}[t]
 \centering 
 \includegraphics[width=0.98\textwidth,keepaspectratio]{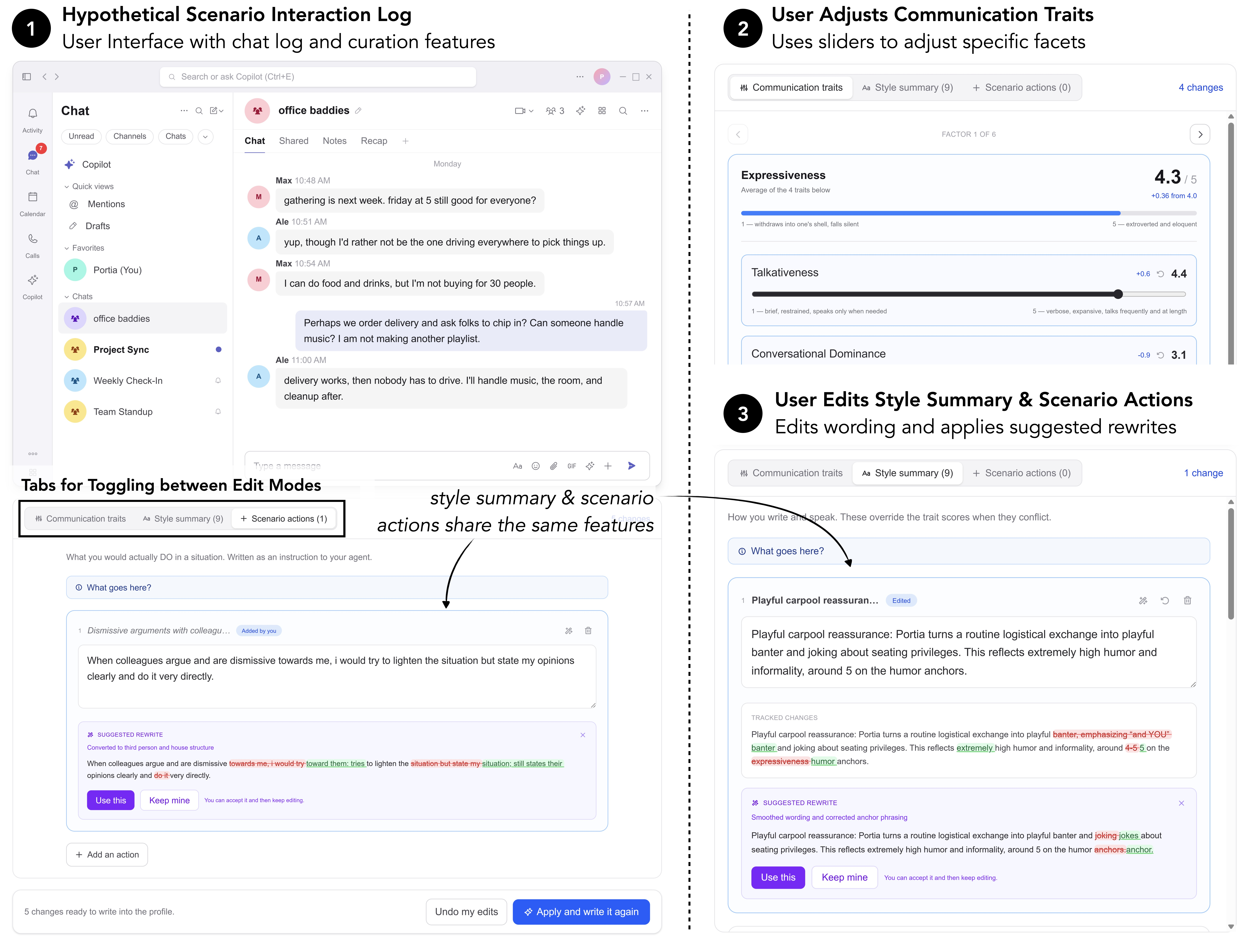}
 \caption{Profile-based Curation Approach with Toy Scenario. Numbered bullets indicate features of the user interface and workflow. (1) Interface with hypothetical scenario interaction log and tabs for toggling between edit modes. (2) User proposes changes to facets of the communication traits through sliders. (3) User creates, edits, and deletes style notes and scenario actions using the second and third tabs; the system proposes suggested rewrites based on user input.}
 \label{fig: prompt-based curation}
\end{figure*}

The third step is profile inference (Figure \ref{fig: pre-study system design}C), where the turn-by-turn examples are used to generate (1) the 23 facet scores that make up the Communication Style Inventory (CSI) \cite{devries2013}, (2) communication style summary, and (3) four hypothetical workplace scenarios. CSI is one prominent validated instrument for quantifying how individuals communicate in social scenarios, and does so through 23 facets grouped into six dimensions (e.g., expressiveness, preciseness). While the facets are typically constructed through a 96-item questionnaire \cite{devries2013}, our work follows the same approach as \cite{shang2026} by inferring the facet scores using the extracted turn-by-turn examples. The first two components form the initial system prompt along with instructions and facet definitions, saved as a JSON file alongside the scenarios.

The hypothetical scenarios are generated by sampling from five categories of workplace scenarios: (1) conflict and psychological safety, (2) feedback and relational accountability, (3) role clarity and process alignment, (4) upward self-advocacy and recognition, and (5) workload and boundary negotiation. 
We identified these five categories based on findings from a preliminary study of AI advocacy and practical usage of AI to enable information workers. These scenarios were also co-constructed with expert partners in the area of influence of sociocultural factors on relationships.

The system generates four of the five categories that are deemed most appropriate and realistic based on each user's workplace, as our user study requires each participant to view four scenarios. OpenAI's GPT 5.6 Sol model is used for these inferences (see Appendix for prompts). Rather than using a fixed set of four categories for all participants, we tailored the selection to each user. This ensures that all five categories are sampled across participants while accommodating differences in roles and work contexts, since evaluating an agent in a situation a user rarely encounters may feel unrealistic. To increase the generalizability of our work's findings, the four scenarios are randomly assigned to four social contexts that vary in two modalities (i.e., chat, video) and two group size (i.e., one-on-one/dyad, triad). Each scenario is captured by a scenario description, as well as persona and goal descriptions of the social others involved.

\begin{figure*}[t]
 \centering 
 \includegraphics[width=0.98\textwidth,keepaspectratio]{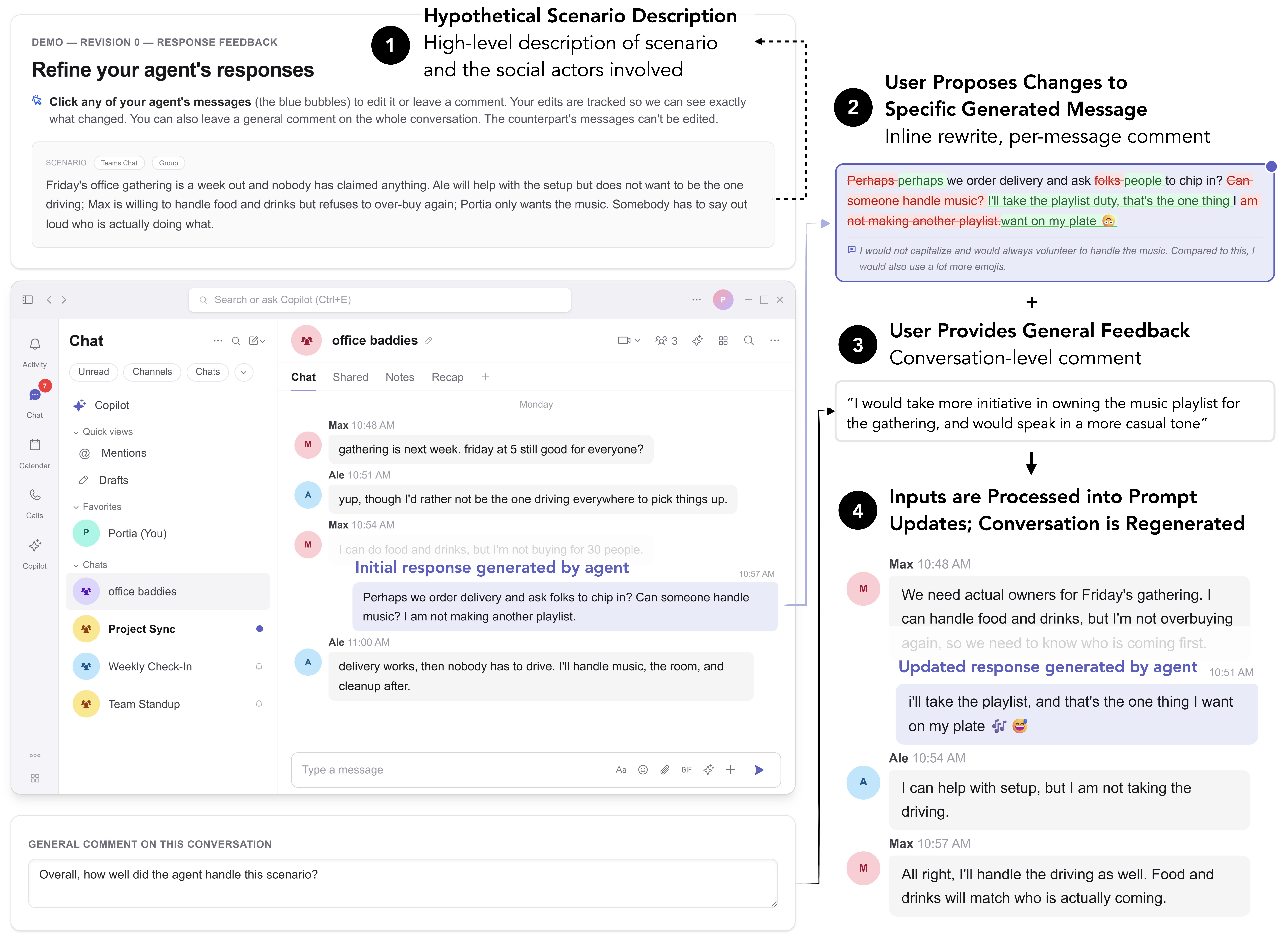}
 \caption{Log-based Curation Approach with Toy Scenario. Numbered bullets indicate features of the user interface and workflow. (1) Summary of the scenario snippet. (2) User proposes in-line rewrites and per-message comments. (3) User provides conversation-level comment. (4) User submits feedback, the system interprets them to change the system prompt, and the interaction log is regenerated and presented to the user. Profile circles display participants' initials, and names appear beside message timestamps.}
 \label{fig: log-based curation}
\end{figure*}

\subsection{Generating Interaction Logs}
Our system generates hypothetical interaction logs using a director architecture, with a single model call using OpenAI's GPT 5.6 Sol model that produces the entire multi-party interaction \cite{chen2023, park2022}. We selected this approach over simulating each actor with a separate agent as it is more computationally efficient, and avoids compounding dialogue generation across multiple turns, a process documented to exhibit lower aptitude and higher unreliability compared to single-turn conversation tasks \cite{laban2026}. Our approach is not immune to such problems, but it does not accrue them over turns, and its lower latency supports the repeated review-and-refine cycles that agent curation requires.


The director system prompt is structured into five parts: (1) a preamble outlining the model's goal as a conversation director, (2) scenario and setting description that outline the workplace scenario, modality, and group size, (3) character description of persona and goals of the social others along with the user's profile prompt, (4) grounding and conversation rules (e.g., natural speaker selection in group settings, no inventing names, no subplots), and (5) expected output format. The conversation rule also bounds the generated interaction to between two and ten turns, which allows for natural variation in social exchanges while managing reading load.

Depending on the assigned scenario modality, we present the generated interaction logs through interface mock-ups of either (1) a text-based chat, or (2) a video call with the turn-by-turn interactions shown under a live transcription feature (see Figure \ref{fig: mockups} for screenshot interface). 
We chose these modalities because they are the organization's predominant communication channels and differ in self-presentation norms that may shape how agents communicate and how users evaluate them \cite{fernandez2025, kumar2021}.

In both modalities, participants stepped through conversation turns using on-screen controls or the arrow keys. Profile circles displayed conversants' initials, with names shown beside message timestamps. No profile images were shown in either modality.

\subsection{Profile- and Log-based Curation Approaches}
We designed two curation approaches, one where the user curates through providing feedback and making direct changes to the generated messages in hypothetical scenario and another where they make direct edits to the agent's profile (Table \ref{tab: curation comparisons}). 

\subsubsection{Profile-Based Curation} 
The first approach is curation by directly editing the agent profile used to generate the mimetic agent's behaviors. As seen in Figure \ref{fig: prompt-based curation}, a user is given three tabs located at the bottom of the interaction log, one for editing the communication traits, one for style summary, and one for scenario actions. The interface is pre-populated with the user's inferred profile from their workplace data. 

Communication traits are edited through sliders from 1--5 scales, with pages separating groups of facets that make up the six dimensions \cite{devries2013}. The style summary page displays the communication style bullet points of the user. In this tab, a user can delete, add, and edit style notes. When users add or edit style notes, the system suggests a rewrite that preserves the original meaning while aligning with the style of surrounding notes (i.e., heading followed by elaboration). Users can then accept the suggestion or retain their original wording. The scenario action feature functions the same as the style summary feature and allows for adding, editing, and deleting of scenario actions. Inferred profiles begin without any scenario actions, so users must first create an action before they may edit or delete bullet points. When a user submits their edits and changes, the system prompt is updated based on the changes made to the profile, to which the interaction log is regenerated for the hypothetical workplace scenario, making up one curation cycle.

\subsubsection{Log-Based Curation} A user provides feedback in the log-based curation approach in three ways (Figure \ref{fig: log-based curation}): inline rewrites, per-message comments, and conversation-level comments. With this approach, a user's feedback towards the mimetic agent is grounded in the hypothetical interaction log. When the user submits their feedback, the system runs three concurrent requests that differ by their instructions and which slice of the mimetic agent's system prompt they are to update, one for updating the 23 facet scores of CSI traits \cite{devries2013}, one for style notes, and one for scenario actions. All three tasks share the same preamble that introduces the context and provides the list of edits made by the user. Then, each request is specified by task-specific instructions, such as how creation, deletion, and editing of style notes should be determined and formatted. Prompts used for inferring system prompt changes are included in the Appendix.
As the three requests handle mutually-exclusive components of the system prompt, the proposed and inferred changes are merged into the system prompt, and the updated prompt is used to regenerate the interaction log for the hypothetical workplace scenario, completing one curation iteration.

\begin{figure*}[t]
 \centering 
 \includegraphics[width=0.85\textwidth,keepaspectratio]{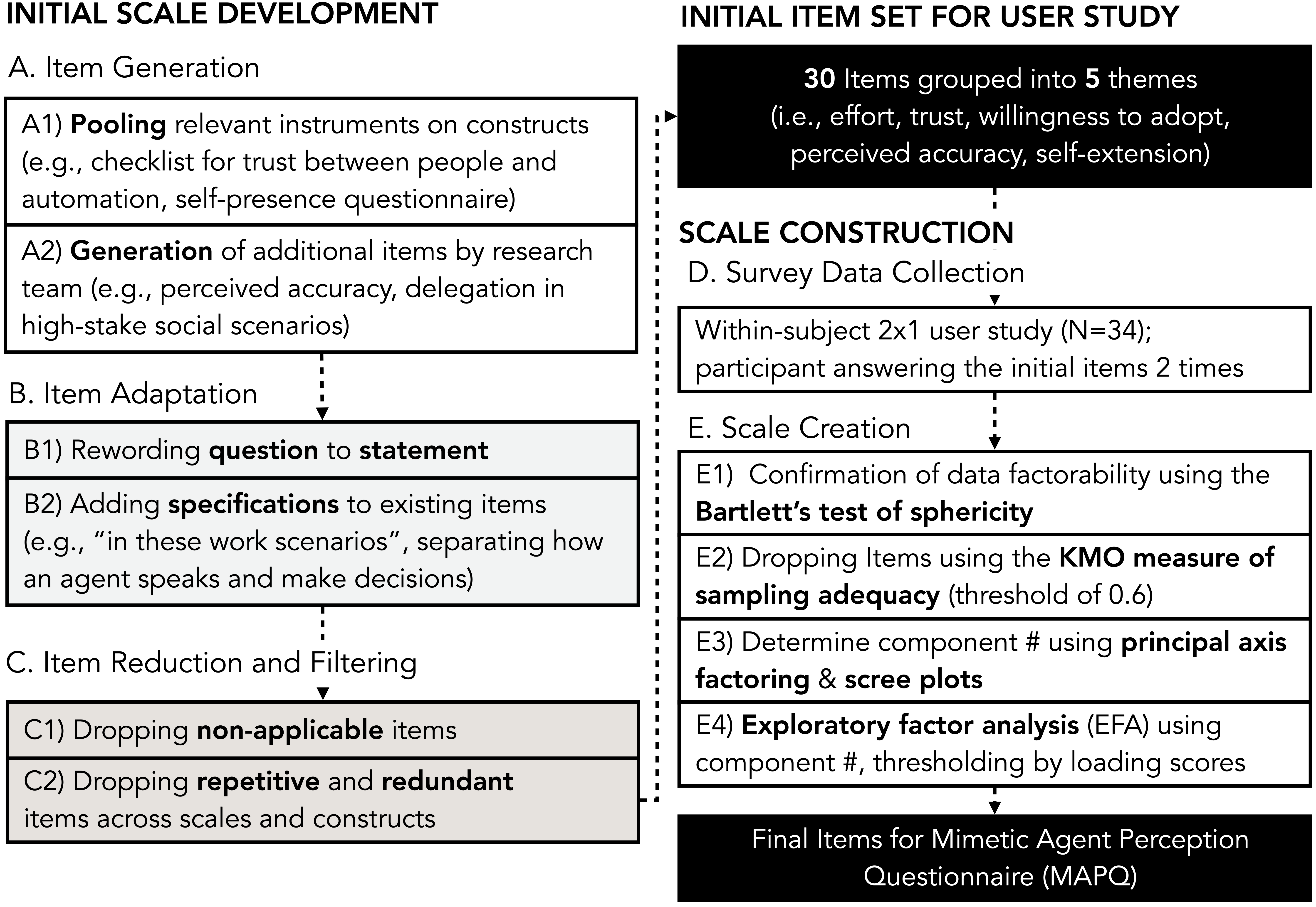}
 \caption{Overview of Scale Development Procedure. The procedure spans five steps, namely item generation, item adaptation, item reduction and filtering, survey data collection, and finally scale creation.}
 \label{fig: MAPQ procedure}
\end{figure*}


\section{Measuring the Perception of Mimetic Agents}

\subsection{Initial Questionnaire Development}
\label{sec: initial questionnaire development}
We constructed the initial items used for the mimetic agent perception questionnaire in three steps (Figure \ref{fig: MAPQ procedure}). The first is \emph{item generation} (Figure \ref{fig: MAPQ procedure}A), which involved (1) an initial collection of relevant instruments, followed by (2) generation of additional items by an expert panel of eight researchers. The panel consisted of the authors of this work and one additional researcher with expertise in qualitative studies of AI clones. Scales used include the Checklist for Trust between People and Automation \cite{jian2000}, the Trust Scale for Explainable AI \cite{hoffman2023, Perrig2023,choudhuri2025}, the Self-Presence Questionnaire \cite{ratan2009}, and UTAUT's behavioral intention to use dimension \cite{chang2012, venkatesh2003}.
Items proposed by the expert panel included perceived accuracy and willingness to adopt in different social scenarios such as high-stake situations. This yielded 48 items.

The second step is \emph{item adaptation} (Figure \ref{fig: MAPQ procedure}B). For consistency, items framed as questions were rephrased as agreement statements. We added contextual specifications to overly-vague adoption items (e.g., adding "in these work scenarios") and separated broad accuracy items into distinct statements about the agent's speech and decision-making.

The third step is \emph{item reduction and filtering} (Figure \ref{fig: MAPQ procedure}C), which concerned dropping items that were (1) comparatively less applicable to mimetic agents (e.g., ``The mimetic agent has integrity'' \cite{jian2000}), or (2) redundant across multiple scales (e.g., dropping ``I am confident in [the tool]. I feel that it works well.'' \cite{Perrig2023, choudhuri2025} and keeping ``I am confident in the system'' \cite{jian2000}). 
We grouped the remaining 30 items into 5 themes evaluated on 7-point Likert scales (1=Strongly Disagree, 7=Strongly Agree): effort, trust, willingness to adopt, perceived accuracy, and self-extension (Table \ref{tab:initial questionnaire}). 

\begin{table*}[t]
\centering
\small
\setlength{\tabcolsep}{3pt} 
\begin{tabular}{p{2.6cm} p{10.5cm}}
\toprule
\textbf{Construct} & \textbf{Item}\\
\midrule

\multirow{4}{*}{Effort \cite{ratan2009}}
& I put in effort into creating and curating this mimetic agent.*\\
& I put in effort into reviewing this mimetic agent.*\\
& I have customized this mimetic agent to make it speak the way it does.\\
& I have customized this mimetic agent to make it act the way it does.\\

\midrule

\multirow{6}{*}{Trust \cite{jian2000,hoffman2023,Perrig2023, choudhuri2025}}
& In these workplace scenarios, this mimetic agent's actions will have a harmful or injurious outcome.\\
& In these workplace scenarios, I am confident in this mimetic agent.\\
& In these workplace scenarios, this mimetic agent is reliable.\\
& In these workplace scenarios, I can trust this mimetic agent.\\
& In these workplace scenarios, this mimetic agent is deceptive.\\
& In these workplace scenarios, I am familiar with this mimetic agent.\\

\midrule

\multirow{6}{*}{\shortstack[l]{Willingness\\to Adopt\\(Ours, \cite{chang2012,venkatesh2003})}}
& I intend to use this mimetic agent in the future.\\
& I predict I would use this mimetic agent in the future.\\
& I am comfortable allowing this mimetic agent to represent me at work.\\
& I am concerned about how this mimetic agent will represent me at work.\\
& I am comfortable having this mimetic agent represent me in a higher-stakes conversation at work.\\
& I am comfortable having this mimetic agent communicate on my behalf without me reviewing the generated responses first.\\
    
\midrule

\multirow{2}{*}{\shortstack[l]{Perceived\\Accuracy (Ours)}}
& This mimetic agent speaks similarly to how I would speak.\\
& This mimetic agent makes decisions similarly to how I would make decisions.\\

\midrule

\multirow{12}{*}{\shortstack[l]{Self-Extension \cite{ratan2009}}}
& I feel close to the interactions this mimetic agent participates in.\\
& When something happens to this mimetic agent, it feels like it is happening to me.\\
& I can participate in social interactions through this mimetic agent.\\
& This mimetic agent is a part of myself.\\
& This mimetic agent is an extension of myself.\\
& When happy events happen to this mimetic agent, I feel happy.\\
& When surprising events happen to this mimetic agent, I feel surprised.\\
& When sad events happen to this mimetic agent, I feel sad.\\
& When upsetting events happen to this mimetic agent, I feel angry.\\
& It is important that this mimetic agent portray a specific identity of mine.\\
& This mimetic agent represents some aspects of me.\\
& I care about this mimetic agent.\\

\bottomrule
\end{tabular}
\caption{30 Items Generated from Initial Questionnaire Development. The items span five constructs: effort, trust, willingness to adopt, perceived accuracy, and self-extension. Asterisks indicate items dropped during scale construction for KMO values below 0.6.}
\label{tab:initial questionnaire}
\end{table*}

\begin{table*}[t]
\centering
\footnotesize
\setlength{\tabcolsep}{2.5pt} 
\begin{tabular}{p{1.25cm}p{1.25cm}p{9.2cm}p{0.35cm}p{0.35cm}p{0.35cm}}
\toprule
\textbf{Construct} &
\smash{\parbox[t]{\linewidth}{\raggedright\textbf{Prev. Construct}}} &
\textbf{Item} &
\multicolumn{3}{c}{\textbf{Factor}} \\[-0.5pt]
& & &
\multicolumn{1}{c}{\textbf{1}} &
\multicolumn{1}{c}{\textbf{2}} &
\multicolumn{1}{c}{\textbf{3}} \\
\midrule

\multirow{15}{*}{\shortstack[l]{Acceptance\\$(\alpha$=.94)}}
& \multirow{6}{*}{Trust}
& \cellcolor{retained} In these workplace scenarios, I can trust this mimetic agent.& \textbf{.85} & & \\
& & \cellcolor{retained} In these workplace scenarios, I am confident in this mimetic agent.& \textbf{.80} & & \\
& & \cellcolor{retained} In these workplace scenarios, this mimetic agent is reliable.& \textbf{.68} & &\\
& & In these workplace scenarios, this mimetic agent's actions will have a harmful or injurious outcome (R). & .60 & & \\
& & In these workplace scenarios, this mimetic agent is deceptive (R). & .53 & & \\
\cmidrule{2-6}
& \multirow{8}{*}{Adoption}
& \cellcolor{retained} I am comfortable allowing this mimetic agent to represent me at work. & \textbf{.89} & &\\
& & \cellcolor{retained} I am comfortable having this mimetic agent communicate on my behalf without me reviewing the generated responses first. &\textbf{.88} & &\\
& & \cellcolor{retained} I intend to use this mimetic agent in the future. & \textbf{.64} & &\\
& & I predict I would use this mimetic agent in the future. & .61 & &\\
& & I am concerned about how this mimetic agent will represent me at work (R). & .61 & &\\
& & I am comfortable having this mimetic agent to represent me in a higher-stakes conversation at work, like a disagreement or a formal request. & .59 & &\\

\midrule

\multirow{8}{*}{\shortstack[l]{Self-\\Extension\\($\alpha$=.93)}}
&
\multirow{8}{*}{\shortstack[l]{-}}
& \cellcolor{retained} When upsetting events happen to this mimetic agent, I feel angry. & & \textbf{.96} &\\
& & \cellcolor{retained} When sad events happen to this mimetic agent, I feel sad. & & \textbf{.92} &\\
& & \cellcolor{retained} When something happens to this mimetic agent, it feels like it is happening to me. & & \textbf{.88} &\\
& & \cellcolor{retained} When happy events happen to this mimetic agent, I feel happy.& & \textbf{.84} &\\
& & \cellcolor{retained} I feel close to the interactions this mimetic agent participates in.& & \textbf{.68} &\\
& & When surprising events happen to this mimetic agent, I feel surprised. & & .65 &\\
& & This mimetic agent is a part of myself.& & .57 &\\
& & I care about this mimetic agent. & & .54 &\\

\midrule 
\multirow{3}{*}{\shortstack[l]{Alignment\\$(\alpha$=.91)}}
& \multirow{2}{*}{Effort}
& \cellcolor{retained} I have customized this mimetic agent to make it speak the way it does.& & & \textbf{.94}\\
& & \cellcolor{retained} I have customized this mimetic agent to make it act the way it does.& & & \textbf{.88}\\
\cmidrule{2-6}
& Perceived Accuracy
& \cellcolor{retained} This mimetic agent speaks similarly to how I would speak.& & & \textbf{.65}\\

\bottomrule
\end{tabular}

\caption{Factor Structure of Items on Mimetic Agent Perception. We report item loadings in decreasing loading scores. Loading scores below .50 are omitted to reduce visual clutter. Loading scores for items used to calculate the three MAPQ dimensions are bolded and their items shaded. }
\label{tab:final-questionnaire}
\end{table*}

\subsection{Scale Construction}
The first step to scale construction is collecting responses to the 30-item questionnaire (Figure \ref{fig: MAPQ procedure}D). We conducted a within-subject user study (N=34), with participants answering the items two times, once after each curation approach. Scale construction largely followed \cite{carpenter2018}.

We verified data factorability using the psychometric diagnostic criteria and thresholds in \cite{shrestha2021}. Bartlett's test of sphericity was significant ($p$<.001). Using the Kaiser-Meyer-Olkin (KMO) measure of sampling adequacy, we dropped two effort items whose values fell below the recommended threshold of 0.6; the overall KMO for the remaining 28 items was .85. We determined the number of factors to retain using parallel analysis, which is recognized as a stronger alternative to the Kaiser criterion for avoiding over-extraction \cite{hayton2004}. A parallel analysis using principal axis factoring indicated that the first three factors exceeded the simulated random-noise threshold. We therefore conducted an exploratory factor analysis (EFA) with three factors on the remaining 28 items, using the \texttt{psych} package in R with principal axis extraction and oblimin rotation. We chose an oblique rotation because we expected the dimensions of agent perception to be correlated. The three factors accounted for 61.08\% of the variance: 27.93\% for acceptance, 21.66\% for self-extension, and 11.50\% for alignment. For readability, Table~\ref{tab:final-questionnaire} shows only loadings above .50.

The three factors map closely to the five constructs in our theoretical formulation (\textbf{RQ2a}). The first factor contained items on trust and adoption. We refer to this factor as \textit{acceptance}, since it captures one's readiness to rely on and delegate to a mimetic agent. The emergence of this factor suggests that trust and adoption may not be empirically distinguishable in our setting. This interpretation aligns with literature positioning trust as an antecedent of adoption \cite{gefen2003, lee2004, glikson2020}, and suggests users may experience these judgments as one evaluative dimension. We selected the six highest-loading items, which contained three from trust, and three from adoption. Items were aggregated to create one score ($\alpha$=.94, M=3.77, SD=1.49).

The second factor consisted exclusively of items on \emph{self-extension}, so we retain its name. 
This factor provides preliminary evidence that whether one considers a mimetic agent as part of their extended self represents a separable psychological construct from alignment and acceptance. We selected the five highest-loading items and averaged them to create one score ($\alpha$=.93, M=2.67, SD=1.46). The items most explicitly linked to incorporating the agent into the self (e.g., ``This mimetic agent is an extension of myself'') were not selected, while the retained items reflect emotional responses to events happening to the agent. Such responses are consistent with Belk's account \cite{belk1988}, which treats emotional reactions to what happens to a possession as evidence of its incorporation into the self. However, they may not capture the sense of the agent as part of oneself \cite{ratan2009}, so we interpret this dimension primarily as affective self-extension.

Finally, the third factor combined items on effort and perceived accuracy. We term this factor \textit{alignment}, as it captures the extent to which the agent matches the user's self-presentation. While theorized separately, effort and perceived accuracy converged into one factor, suggesting participants treated both as reflecting user–agent alignment. All three items were retained and averaged to create one score ($\alpha$=.91, M=4.75, SD=1.45).

In sum, our scale construction process yielded a 14-item instrument spanning the dimensions of alignment, acceptance and self-extension, which we refer to hereafter as the mimetic agent perception questionnaire (MAPQ). Table \ref{tab:mapq-correlations} presents Pearson's correlations at the participant-level (i.e., averaged across curation approaches) for the three dimensions. Given our sample size, this analysis falls below conventional guidelines for factor analysis and treats each participant's two responses as independent observations. We therefore report it as an exploratory account of how items clustered in our data, not as evidence of a validated factor structure.

\begin{table}[t]
\centering
\caption{Pearson Correlations of MAPQ Dimensions. Values are computed based on participant scores averaged across the curation approaches. (*$p\leq$.05, **$p\leq$.01, ***$p\leq$.001)} 
\label{tab:mapq-correlations}
\begin{tabular}{llccc}
\toprule 
& Dimension & 1 & 2 & 3 \\
\midrule
1 & Acceptance & --- & & \\
2 & Alignment & .57*** & --- & \\ 
3 & Self-Extension & .45** & .36* & --- \\
\bottomrule
\end{tabular}
\end{table}

\section{User Study}
\subsection{Participants}
Power analysis of a repeated-measure 2x1 study design with medium effect size ($f$=0.25), power of 0.8, and $\alpha$ of .05 yielded a sample size of 34. Participants (N=34) were recruited from a single large organization, spanning age ranges of 18-55 (N$_{18-25}$=9, N$_{26-35}$=14, N$_{36-45}$=10, N$_{46-55}$=1), seniority (i.e., intern, full-time) and role functions (i.e., program management, research, engineering). Participants (Female=13, Male=21) self-identified as Asian or Asian-American (N=17), Caucasian (N=6), African, African-American or Black (N=4), Hispanic or LatinX (N=3), Middle Eastern (N=1), more than one race (N=1), or declined to answer (N=2). 
We recruited through internal mailing lists and word-of-mouth. Participants were compensated \$100 for the 90-minute session. 

\subsection{Procedure}
\begin{figure*}[t]
 \centering 
 \includegraphics[width=0.85\textwidth,keepaspectratio]{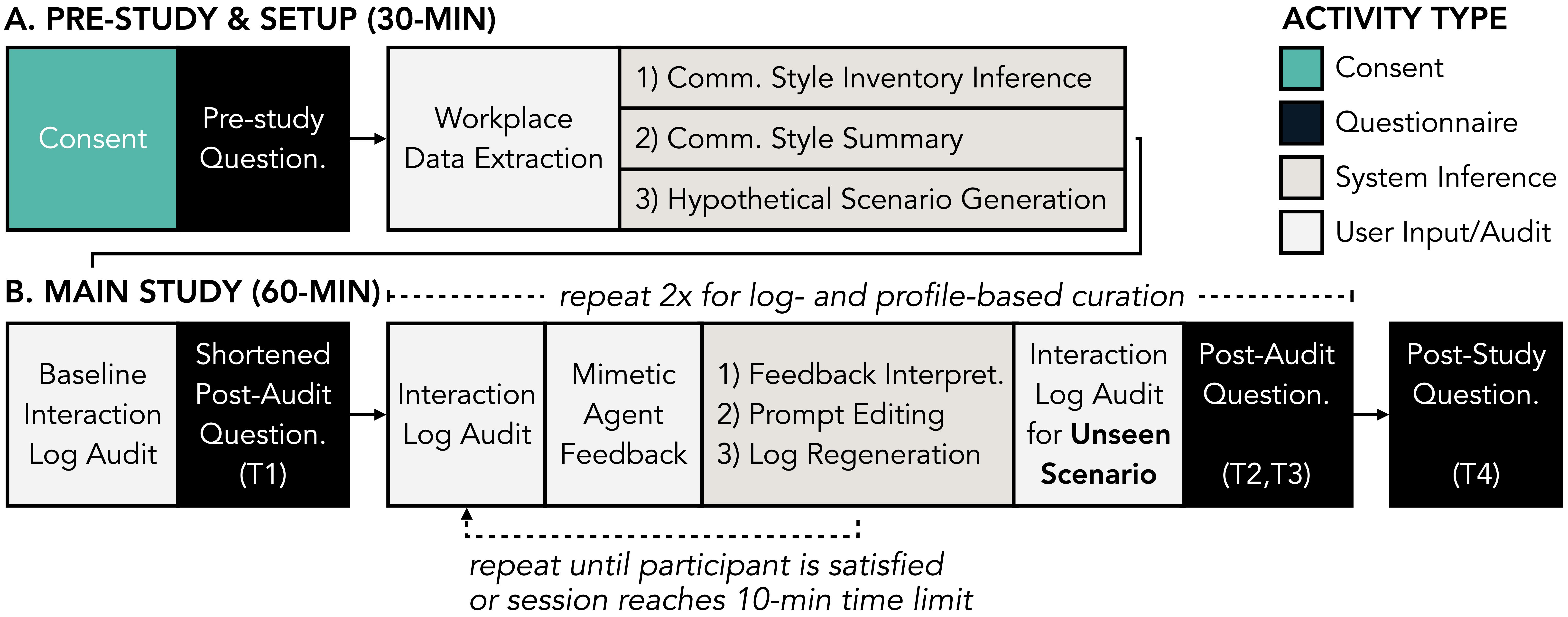}
 \caption{Overview of User Study Procedure. Comm.=Communication; Interpret.=Interpretation; Question.=Questionnaire.}
 \label{fig: study procedure}
\end{figure*}

Our user study consisted of a 30-minute pre-study session (Figure \ref{fig: study procedure}A and B) and a 60-minute main study component (Figure \ref{fig: study procedure}C). The study was administered in-person in a private study room (N=13), or remotely using Microsoft Teams (N=21).

\subsubsection{Pre-Study}
The pre-study component started with the consent form and pre-study questionnaire. Participants were then asked to extract and process their workplace data locally using their computers as outlined in Section \ref{sec: initial mimetic agent creation}. Participants were guided to download two files: a JSON file that contains their mimetic agent system prompt and hypothetical scenarios, and a file summarizing their workplace data.

\subsubsection{Main Study}
The main study began with participants reviewing two interaction logs generated from their initial agent profile. They were asked to review them for at least 90 seconds before moving on. The two scenarios varied in modality, with their presentation order counterbalanced. Notably, these scenarios were reused during curation, with the first scenario used during the first condition block, and the second for the second block. Following the review of both logs, participants answered the shortened post-audit questionnaire (T1).

Then, depending on their condition order, the participant shaped their agents using either profile-based or log-based curation. The participant repeated the condition block two times, once per condition. Each block began with an introduction covering key features of the curation approach. Participants were then guided to complete tutorial tasks using a playground version of the approach. In the profile-based condition, they (1) made changes to the defensiveness score within the CSI traits, (2) deleted a style note, and (3) edited a style note. In the log-based condition, participants made (1) in-line rewrites, (2) per-message comment, and (3) conversation-level comment. 

Following this, the participant was presented with one of the generated interaction logs during the baseline interaction log audit and was allowed to shape the mimetic agent using the curation approach within a 10-minute limit which excluded model inference time. 
The participant could iterate freely: submitting edits, reviewing the regenerated interaction log, and deciding whether further changes were necessary.
Once the participant was satisfied with the agent, or if the total editing time exceeded 10 minutes, one additional interaction log was generated with the curated agent. This scenario was one previously unseen, with a different group size (i.e., dyad, triad) and scenario category, but which shared the same modality as the scenario they spent curating in the same condition block. For example, a participant who curated their agent in a text chat with one conversational partner would see the updated mimetic agent in another text chat with two others. After reviewing this log for at least 90 seconds, the participant responded to a post-audit questionnaire (T2, T3).

Upon completing both condition blocks, the participant completed a post-study questionnaire with questions comparing the two conditions, and reflected on the hypothetical scenarios (T4).
\subsection{Conditions}
We conducted a 2x1 within-subject study, varying the curation approach used to shape mimetic agents. Condition order was counterbalanced. Within each condition, two scenarios of the same modality (i.e., chat, video) are shown to the participant. The two varied in group size (i.e., one-to-one, group) and category of workplace scenario (e.g., conflict vs. role clarity). We kept scenario modality constant within each condition, as communication patterns and curation priorities may differ across modalities (e.g., message capitalization). The pairing of modality and curation approach was counterbalanced across participants.


\subsection{Ethical Considerations and Data Handling}
Constructing mimetic agents from workplace communication raises consent questions that extend beyond the participant: chat logs and meeting transcripts inherently contain messages and speech from colleagues who were not study participants. We took several steps to limit exposure of this third-party information. Data extraction ran locally on each participant's machine, and raw workplace data were never transferred to the research team. To infer profiles, conversation excerpts, including the counterpart turns needed to interpret participants' messages in context, were processed through OpenAI's API under the organization's data agreement. These excerpts served only as transient model input and were not stored, viewed, or analyzed by researchers. Retained artifacts (e.g., profiles, scenarios) contained no information identifying colleagues, and scenarios featured invented characters. No agent was deployed, and no generated message was sent to anyone. The protocol was approved by the organization's institutional review board. We return to the broader problem of bystander consent in Section~\ref{sec: discussion transparency}.

\subsection{Measures}
\subsubsection{Demographics} Participants reported their demographics (i.e., age range, gender, ethnicity) and AI use in the pre-study questionnaire. 
They reported their frequency of use for generative conversational agents on a 5-point Likert scale (Daily=30, Several times a week=3, sometimes=1). They also answered the 10-item 11-point Meta AI literacy scale \cite{koch2024}, with higher values indicating greater literacy. The items were averaged into one score ($\alpha$=.77, M=7.83, SD=0.97). 

\subsubsection{Perception of Mimetic Agent} Participants responded to the 30-item questionnaire in Section \ref{sec: initial questionnaire development} after each condition block (T2, T3). We administered a shortened post-audit questionnaire (T1) after the baseline interaction log audit that consists of 15 of the 30 items (see Appendix). This questionnaire dropped effort items as they are not applicable pre-curation. To reduce participant burden, we retained the single item of ``This mimetic agent is an extension of myself'' from the self-extension items, as single items are considered appropriate for well-defined constructs \cite{robins2001,matthews2022,castro2023}. Table \ref{tab: MAP summ. stats.} presents summary statistics for these measures, covering 1-item measures collected pre- and post-curation and the MAPQ dimensions primarily assessed post-curation.

\begin{table}[t]
\centering
\small
\caption{Means and Standard Deviations for Mimetic Agent Perception Measures (7-point Likert Scale) Collected Pre-Curation (T1) and Post-Curation (T2, T3). Post-Curation values are pooled across curation approaches. Values are reported as M (SD).}
\label{tab: MAP summ. stats.}
\begin{tabular}{lcc}
\toprule
\textbf{Measure} & \textbf{Pre-Curation} & \textbf{Post-Curation} \\
\midrule

\multicolumn{2}{l}{\textbf{1-Item}} \\
\hspace{0.25cm}Perceived Accuracy (Act) & 3.88 (1.45) & 4.46 (1.55)\\
\hspace{0.25cm}Perceived Accuracy (Speak) & 3.06 (1.48) & 4.34 (1.66)\\
\hspace{0.25cm}Self-Extension & 2.62 (1.33) & 3.31 (1.76)\\

\addlinespace

\multicolumn{2}{l}{\textbf{MAPQ}} \\
\hspace{0.25cm}Acceptance & 3.63 (1.32) & 3.77 (1.49)\\
\hspace{0.25cm}Alignment & - & 4.75 (1.45) \\
\hspace{0.25cm}Self-Extension & - & 2.67 (1.46) \\

\bottomrule
\end{tabular}
\end{table}

\subsubsection{Self-Concept Clarity} Participants reported their sense of self-concept clarity \cite{campbell1996} after condition blocks (T2, T3). As the original items were used to capture trait-level characteristics, we adapted them to capture momentary states (e.g., appending ``In this moment'', changing the tense of the items) following past literature \cite{han2024,horstmann2020}. To reduce study duration and workload, we reduced the 12-item questionnaire by selecting the five items with the highest loading scores ($\geq.66$) \cite{campbell1996}, which were averaged to create one score ($\alpha$=.78, M=5.64, SD=0.98).

\subsubsection{Curation Preferences} Participants answered three questions on curation preferences in the post-study questionnaire (T4), covering control (``Which curation approach did you feel gave you more control over the outcome?''), effectiveness to use (``Which curation approach did you find to be more effective to use?''), and ease of use (``Which curation approach did you find easier to use?''). They explained their decisions in open-ended responses.

\subsubsection{Scenario Comparison} In the post-study questionnaire (T4), participants ranked the four scenarios they observed by how comfortable they would be having a mimetic agent respond on their behalf. The ranking is reverse-coded, with higher values indicating greater comfort (1=Least Comfort, 4=Most Comfort). They then justified their ranking in an open-ended question.

\subsubsection{Behavioral Measures} During curation, we collected several interaction traces. The first three measures were captured in both curation approaches, namely the number of user edits (M$_{profile}$=10.79, SD$_{profile}$=6.73, M$_{log}$=8.00, SD$_{log}$=2.44), number of iterations (M$_{profile}$=2.26, SD$_{profile}$=1.68, M$_{log}$=2.44, SD$_{log}$=1.54), and time spent on curation in seconds (M$_{profile}$=422.87, SD$_{profile}$=163.23, M$_{log}$=440.17, SD$_{log}$=140.62). For profile-based curation, each change in CSI traits, or addition, deletion, and edit to a style note and scenario action was labeled as one edit. For log-based curation, each inline rewrite, per-message comment, and conversation-level comment was considered as one edit. 

We collected three additional behavioral measures during profile-based curation, namely the total amount of changes made to CSI traits (e.g., humor), operationalized as the sum of deltas across all CSI edits (M=7.45, SD=8.10), number of words added through style notes and scenario actions (M=34.76, SD=36.34), and number of words deleted through editing and deleting style notes and scenario actions (M=25.03, SD=59.14). CSI trait values ranged 1--5, so any one edit can produce at most a 4-point change. We extracted three behavioral measures during log-based curation: the number of words written in conversation-level comments (M=77.12, SD=60.10), the number of words added through inline rewrites (M=38.00, SD=32.13), and the number of words deleted through inline rewrites (M=58.56, SD=41.02). 

\subsection{Qualitative Analysis}
We analyzed participants' open-ended responses explaining their curation preferences and their scenario comfort rankings using a hybrid inductive--deductive approach \cite{fereday2006}. One author first coded all responses inductively, generating codes from the data without a predefined framework, and grouped related codes into candidate themes. These themes were reviewed by the research team. The same author applied the resulting codebook deductively to all responses, labeling each response with every theme it reflected. Because coding served to identify recurring patterns in participants' reasoning rather than to support statistical inference, we did not compute inter-rater reliability \cite{mcdonald2019}. Participants could contribute to multiple themes and reported counts reflect the number of participants per theme.

\section{Study Results} \label{sec: results}

\begin{figure}[t]
 \centering 
\includegraphics[width=0.48\textwidth,keepaspectratio]{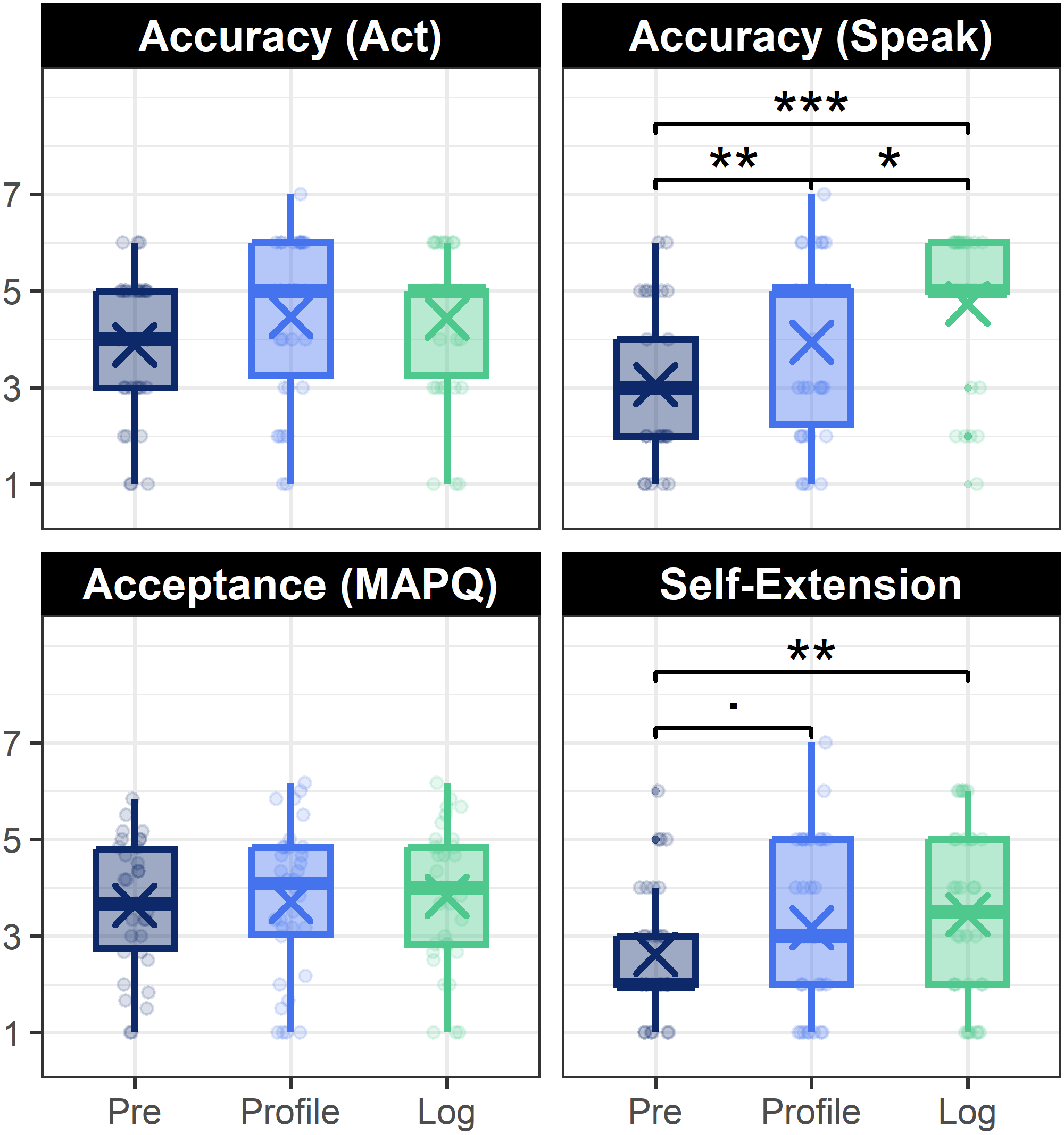}
 \caption{Pre-Curation and Post-Curation Perception of Mimetic Agents. Significant contrasts are shown (\raisebox{0.3ex}{\scalebox{0.5}{$\bullet$}}\ $p\leq$.1, *$p\leq$.05, **$p\leq$.01, ***$p\leq$.001)}
 \label{fig: rq1a_1}
\end{figure}

\subsection{Curation Approaches and Perception of Mimetic Agents}
For \textbf{RQ1a}, we report findings from two analyses: one examining the pre- and post-curation self-report measures, one comparing post-curation measures. All models are built in R. Linear mixed-effects models are built using the lme4 and lmerTest packages, with significance evaluated at $\alpha$=.05. Post-hoc contrasts are reported after Bonferroni correction.

For the first analysis, we built linear mixed-effect models predicting self-report outcomes collected across T1, T2, and T3, with condition (i.e., pre-curation, profile-based, log-based) as fixed effect and participant as random effect. Modality of hypothetical scenario was not included as participants were shown both modalities prior to T1. Four outcomes were modelled: the two perceived accuracy items on how the agent spoke and made decisions, the acceptance MAPQ construct, and the one item on self-extension. It was not possible to reconstruct the alignment MAPQ dimension, as participants had not yet curated their agents at T1 and were therefore not asked the two items on customization. Notably, the one-item self-extension question collected from T1--3 was not kept in the final MAPQ; that said, it correlated strongly with the 5-item self-extension construct ($r$=.62), so we deemed it appropriate to consider it as a proxy for self-extension. Likewise, while the accuracy item on decision making was not included in the final MAPQ, we discuss it here for completeness.

Figure \ref{fig: rq1a_1} summarizes our findings. Condition non-significantly predicted perceived accuracy in decision making ($p=.083$), and significantly predicted perceived accuracy in speech ($p$<.001). Post-hoc analysis revealed that compared to perceived accuracy in speech reported before curation, participants reported greater perceived accuracy after log-based curation ($b$=1.68, SE=0.29, $p$<.001) and profile-based curation ($b$=0.88, SE=0.29, $p$=.0091). Perceived accuracy in speech reported after log-based curation was significantly higher than those after profile-based curation ($b$=0.79, SE=0.29, $p$=.022). Condition failed to predict acceptance ($p$=.64), though it significantly predicted self-extension ($p$=.0038). Post-hoc analysis showed that participants reported greater self-extension after log-based curation compared to pre-curation ($b$=0.82, SE=0.24, $p$=.0033), and that self-extension was marginally higher after profile-based curation compared to pre-curation ($b$=0.56, SE=0.24, $p$=.071). These findings suggest that curation increased perceived speech accuracy under both approaches, increased self-extension under log-based curation, and did not increase acceptance. Because comparing a significant with a non-significant effect does not test their difference \cite{gelman2006}, we directly compared within-person change from pre-curation for speech accuracy and the remaining constructs of acceptance and self-extension. Perceived speech accuracy rose more than acceptance ($M_\Delta$=1.28 vs. 0.13; difference=1.14, 95\% CI [0.61, 1.68], $t$(33)=4.38, $p$<.001). This pattern held under both log-based ($M_\Delta$=1.68 vs. 0.19; difference=1.49, 95\% CI [0.86, 2.12], $t$(33)=4.81, $p$<.001) and profile-based curation ($M_\Delta$=0.88 vs. 0.08; difference=0.80, 95\% CI [0.27, 1.33], $t$(33)=3.08, $p$=.004). In contrast, perceived speech accuracy's increase from pre-curation did not differ significantly in magnitude from that of self-extension ($M_\Delta$=1.28 vs. 0.69; difference=0.59, 95\% CI [-0.11, 1.29], $t$(33)=1.71, $p$=.097). Curation therefore raised perceived accuracy more than acceptance, while evidence for self-extension was inconclusive.

Our second analysis focuses on the post-curation MAPQ scores. We built linear mixed-effect model predicting acceptance, alignment, and self-extension using condition (i.e., log-based, profile-based), order of condition (i.e., first, second), and modality of scenario (i.e., chat, video) as fixed effects, and participant as random effect. When reporting parameter estimates, profile-based curation and chat modality are set as reference levels.

\begin{figure}[t]
 \centering 
\includegraphics[width=0.48\textwidth,keepaspectratio]{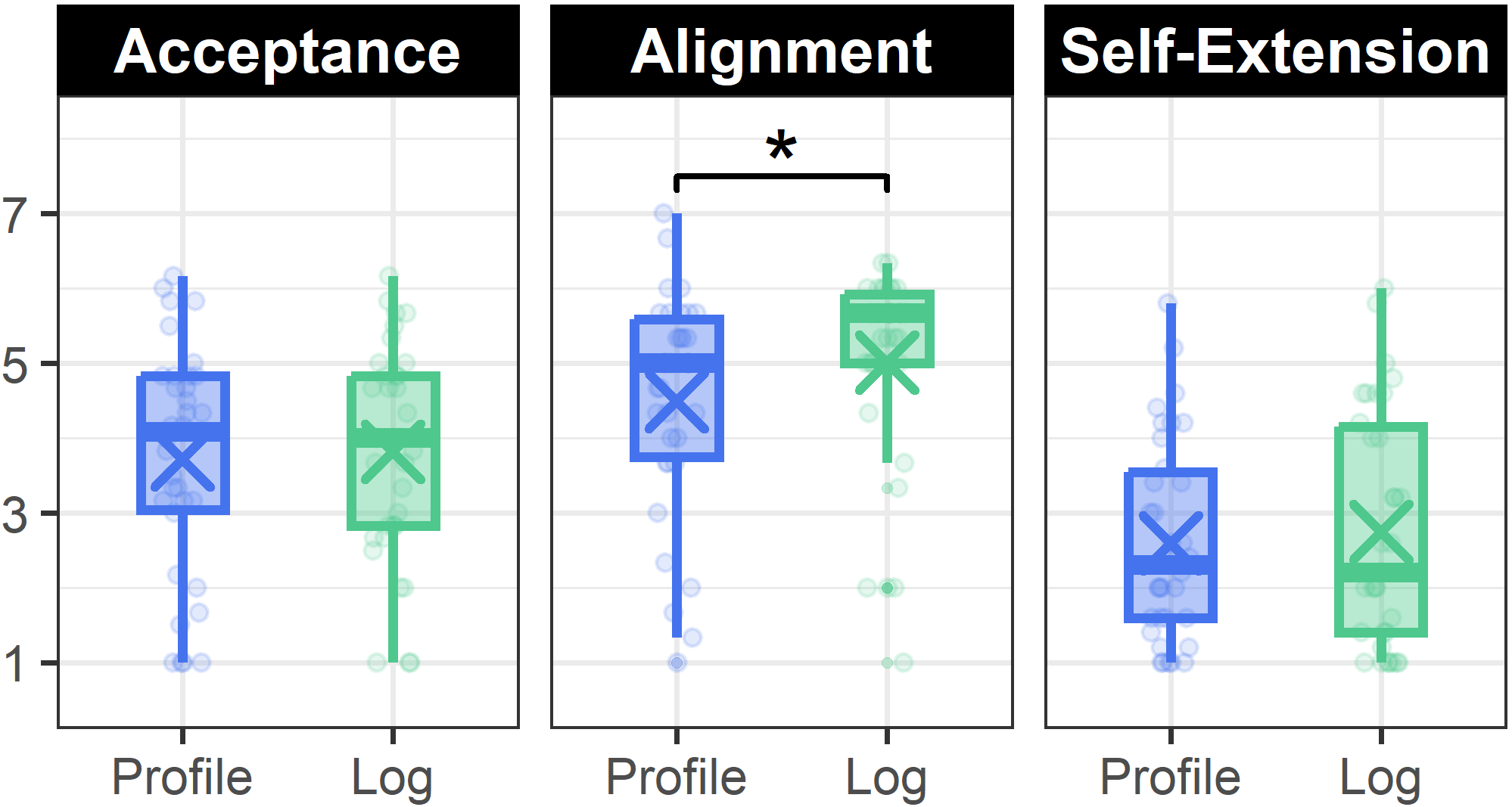}
 \caption{Post-Curation Perception of Mimetic Agents with MAPQ Dimensions. Significant contrasts are shown (*$p\leq$.05).}
 \label{fig: rq1a_2}
\end{figure}

We present findings in Figure \ref{fig: rq1a_2}. For acceptance, there were no main effects for condition ($b$=-0.10, SE=0.22, $p$=.65), order of condition ($b$=0.11, SE=0.22, $p$=.61), or modality ($b$=-0.031, SE=0.22, $p$=.89). For alignment, there were no significant effects for order of condition ($b$=0.082, SE=0.23, $p$=.72) or modality ($b$=-0.064, SE=0.23, $p$=.78), while participants reported significantly greater alignment after log-based curation compared to profile-based curation ($b$=0.51, SE=0.23, p=.035). Finally, the model for self-extension revealed no main effects for condition ($b$=0.15, SE=0.16, $p$=.35), order of condition ($b$=0.013, SE=0.16, $p$=.93), or modality ($b$=-0.12, SE=0.16, $p$=.43).

\begin{table}[t]
\centering
\begin{tabular}{l c c c}
\toprule
\textbf{Dimension} & \textbf{Profile-Based} & \textbf{Log-Based} & \textbf{\textit{p}-value} \\
\midrule
Control      & 12 & 22  & .12 \\
Effectiveness  & 13 & 21  & .23 \\
\textbf{Ease of Use} & \textbf{10}  & \textbf{24} & \textbf{.024*} \\
\bottomrule
\end{tabular}
\caption{Preferences between Curation Approaches. Significant comparisons are bolded (*$p\leq$.05).}
\label{tab:curation_preferences}
\end{table}

\subsection{Control, Effectiveness, and Ease of Use of Curation Approaches}

For \textbf{RQ1b}, we compared curation approaches by their sense of control, effectiveness, and ease of use using two-sided exact binomial tests, evaluating significance at $\alpha$=.05. As shown in Table \ref{tab:curation_preferences}, more participants selected log-based over profile-based curation as the approach that gave them more control (22/34, 64.71\%), was more effective to use (21/34, 61.76\%), and easier to use (24/34, 70.59\%). The differences in preference were non-significant for control ($p$=.12, 95\% CI[.46, .80]) and effectiveness ($p$=.23, 95\% CI[.44, .78]), and was significant for ease of use ($p$=.024, 95\% CI[.53, .85]).

Participants' open-ended responses contextualized the overall preference for log-based curation. Most prominently, 17 participants described log-based curation as providing more direct and granular control because they could modify concrete outputs, address specific problems, and iteratively observe how the agent responded. As P11 explained, \textit{``Being able to edit and modify the agent responses directly felt like I had a bit more control to fix the exact issues I saw in the agent's behavior.''} Participants similarly associated this directness with effectiveness: P18 described being able to provide \textit{``precisely the feedback and guidance that I wanted and yielded more predictable and desirable outcomes.''}

Participants also frequently contrasted the ease of editing concrete messages with the abstraction and complexity of profile-based curation. Ten participants described difficulty articulating their communication preferences as traits or mapping undesirable outputs onto particular profile panels, and six noted that the number of controls made the approach difficult to navigate or its effects hard to predict. P5 summarized this distinction as finding it easier to \textit{``model by doing"} than to \textit{``reason abstractly about inferred traits''}, while P27 stated that it was \textit{``unclear to me how changing any of the elements would change the outcome.''} These accounts help explain why differences emerged for ease of use, as log-based curation reduced the need to translate situated communication preferences into abstract parameters.

Nonetheless, profile-based curation offered a different form of control for some. Six participants valued its explicit options and ability to tune individual aspects of the agent, while four emphasized that higher-level principles might generalize beyond a single interaction. For example, P25 valued being able to \textit{``work with principles rather than the actual response'',} and P20 described profile-based curation as more \textit{``interpretable and generalizable.''} Participants differentiated between the immediate, output-level control afforded by log-based curation and the broader, principle-level control afforded by profile-based curation, which contextualizes the weaker quantitative differences for control and effectiveness.

\subsection{Scenario Context and Comfort in using Mimetic Agents}

\begin{figure}[t]
 \centering 
\includegraphics[width=0.6\textwidth,keepaspectratio]{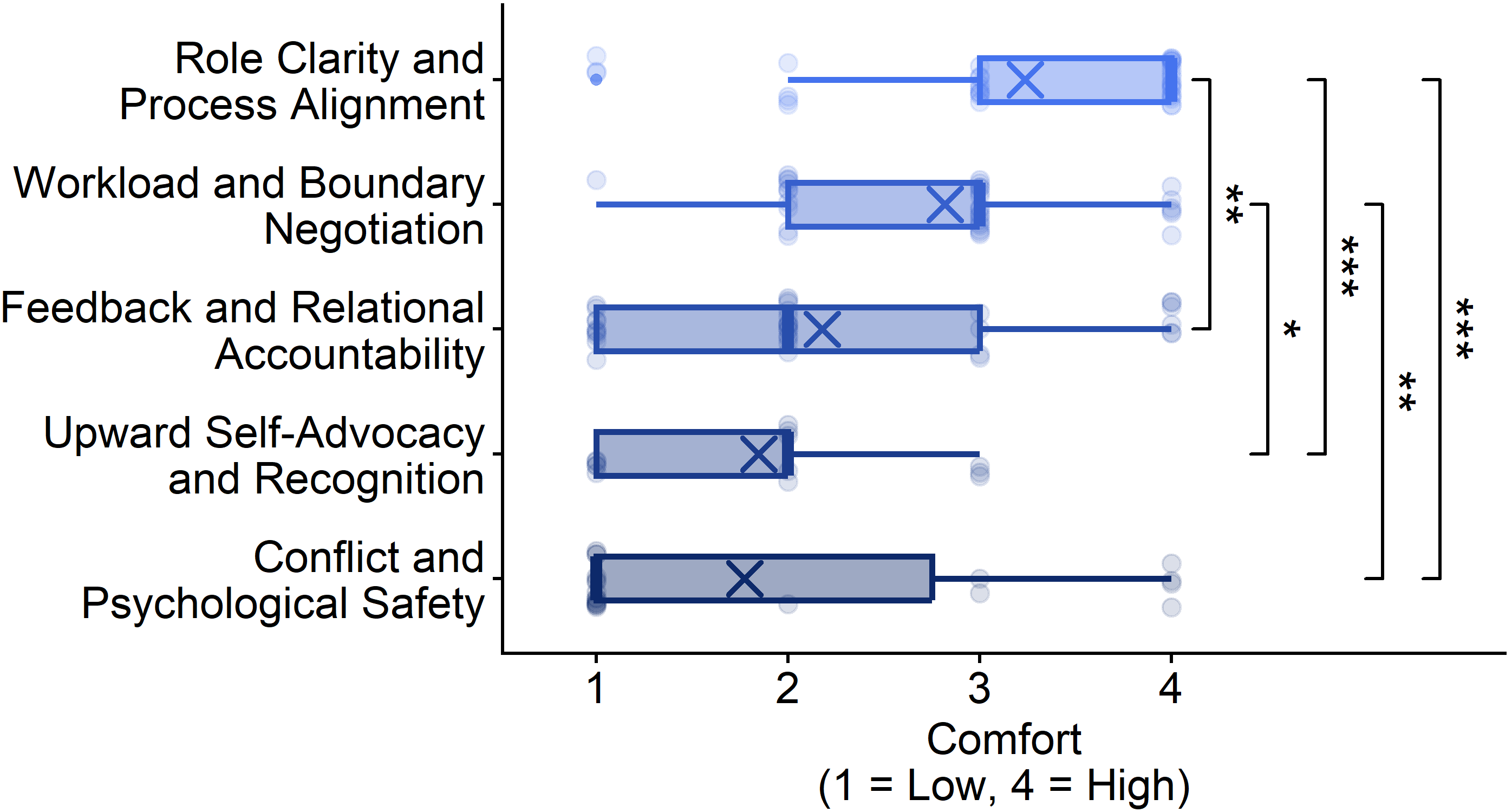}
 \caption{Comfort in Using Mimetic Agent. Significant contrasts are shown (*$p\leq$.05, **$p\leq$.01, ***$p\leq$.001).}
 \label{fig: scenario ranking}
\end{figure}

We examined how scenario characteristics are related to comfort in using mimetic agents (\textbf{RQ2b}). For this, we built a linear model predicting participants' self-report comfort in having a mimetic agent respond on their behalf, using scenario category (i.e., five workplace scenario types), modality (i.e., chat, video), and group size (i.e, dyad, triad). Chat and dyadic scenarios are set as reference levels. The model revealed significant differences across scenarios categories ($p$<.001), and no significant differences across modality ($b$=-0.12, SE=0.17, $p$=.49) and group size ($b$=-0.090, SE=0.18, $p$=.61). Post-hoc analysis (Figure \ref{fig: scenario ranking}) revealed that conflict and psychological safety scenarios were ranked significantly lower in comfort compared to role clarity and process alignment ($b$=-1.43, SE=0.28, $p$<.001) and workload and boundary negotiation ($b$=-1.04, SE=0.27, $p$=.0024). Role clarity and process alignment was rated with higher comfort than feedback and relational accountability ($b$=1.00, SE=0.25, $p$=.0014) and upward self-advocacy and recognition ($b$=1.38, SE=0.33, $p$<.001). Workload and boundary negotiation was rated with higher comfort compared to upward self-advocacy and recognition ($b$=0.99, SE=0.33, $p$=.031).

We contextualize these findings through participants' open-ended responses and identified five themes: stake, task boundedness, interpersonal sensitivity, context availability, and interaction format. First, participants (N=11) frequently distinguished between lower-stakes interactions involving routine clarification, coordination, or logistical work and higher-stakes situations involving long-term consequences, commitments, or potential harm to others. Several explicitly framed comfort in terms of the consequences of failure, noting that \textit{``the higher the stake, the more important it is for me to be there myself''} (P4) and asking \textit{``what scenario would I want my agent to mess up the least in?''} (P4). Participants (N=20) also reported greater comfort when agents handled bounded tasks such as providing updates, answering questions, or other logistical and informational activities. In contrast, they were less comfortable when agents made decisions, advocated on their behalf, negotiated boundaries, or committed to future actions. As P1 explained, \textit{``I need to know what I [the mimetic agent] signed myself up for.''}

Participants (N=21) emphasized interpersonal sensitivity when describing delegation boundaries. Many expressed discomfort with conflict, disagreement, emotional considerations, or interactions that could affect workplace relationships. As one participant explained, \textit{``the more conflict, or potential for conflict, involved, the less I would feel comfortable having an agent represent me''} (P21), while another noted discomfort when \textit{``there are significant human emotions present''} (P26). Relatedly, participants often described comfort as contingent on the audience, with P32 noting that their comfort in having a mimetic agent acknowledge mistakes \textit{``depends on the colleague and their receptiveness to it''}. Participants also highlighted the importance of context availability (N=3), reporting greater comfort when agents had sufficient contextual information to ground their actions and less comfort when situations depended on tacit interpersonal knowledge. Finally, participants discussed interaction format (N=3), expressing greater confidence in chat-based interactions than video calls and in one-on-one conversations than in groups with two other colleagues. 

\subsection{Behavioral Correlates of Perception of Mimetic Agents} \label{sec: behavioral correlates with MAPQ}
We examined how the three MAPQ dimensions related to behavioral traces (\textbf{RQ2c}). We computed Pearson correlations separately per condition ($\alpha$=.05), which avoids treating repeated observations as independent and accommodates condition-specific measures. Behavioral traces values that fall above three standard deviations from the mean were winsorized \cite{blaine2018}. Tables \ref{tab:corr_prompt} and \ref{tab:corr_log} show results from the correlation analyses.

\begin{table}[t] 
\centering 
\caption{Profile-Based Pearson Correlation between Mimetic Agent Perception and Behavioral Traces. Values are reported as $r$ ($p$). Significant and marginally significant correlations ($p\leq$.1) are bolded.} \label{tab:corr_prompt}
\setlength{\tabcolsep}{3pt}
\begin{tabular}{lccc}
\toprule
& \textbf{Acceptance} & \textbf{Alignment} & \textbf{Self-Extension} \\ 
\midrule
Iteration Count & -0.15 (.40) & 0.040 (.82) & 0.094 (.60) \\
Edit Count & \textbf{-0.29 (.092)} & -0.18 (.32) & -0.021 (.91) \\
Time Spent & 0.043 (.81) & -0.13 (.47) & -0.094 (.60) \\
Words Added & 0.14 (.42) & -0.0056 (.98) & -0.034 (.85) \\
Words Deleted & \textbf{-0.37 (.031)} & \textbf{-0.42 (.012)} & -0.27 (.12) \\
CSI Changes & -0.26 (.14) & -0.14 (.43) & 0.011 (.95) \\
\bottomrule 
\end{tabular}
\end{table}

\begin{table}[t] 
\centering
\caption{Log-Based Pearson Correlation between Mimetic Agent Perception and Behavioral Traces. Values are reported as $r$ ($p$). Significant and marginally significant correlations ($p\leq$.1) are bolded.} \label{tab:corr_log}
\setlength{\tabcolsep}{3pt}
\begin{tabular}{lccc} 
\toprule 
& \textbf{Acceptance} & \textbf{Alignment} & \textbf{Self-Extension} \\ 
\midrule
Iteration Count & 0.072 (.69) & 0.056 (.75) & \textbf{0.30 (.089)} \\ 
Edit Count & 0.027 (.88) & -0.011 (.95) & 0.27 (.12) \\ 
Time Spent & 0.016 (.93) & -0.17 (.33) & 0.17 (.34) \\ 
Words Added & 0.077 (.67) & -0.073 (.68) & -0.038 (.83) \\
Words Deleted & -0.12 (.50) & -0.17 (.35) & 0.091 (.61) \\
Comment WC & 0.13 (.47) & 0.024 (.89) & 0.061 (.73) \\ 
\bottomrule 
\end{tabular} 
\end{table}

For profile-based curation, there was a marginally significant correlation between edit count and acceptance ($r$=-0.29, $p$=.092). The number of words deleted through style notes and scenarios actions was negatively and significantly correlated with acceptance ($r$=-0.37, $p$=.031) and alignment ($r$=-0.42, $p$=.012). Changes in CSI traits were weakly and non-significantly correlated with all dimensions of MAPQ. In contrast, behavioral traces were more weakly correlated with perception of mimetic agent in the log-based curation compared to the profile-based curation (Table \ref{tab:corr_log}). No correlation reached significance ($p$s>.05), though iteration count marginally correlated with self-extension ($r$=0.30, $p$=.089). 


\subsection{Curation Process and Self-Concept Clarity}

\begin{figure}[t]
 \centering 
\includegraphics[width=0.4\textwidth,keepaspectratio]{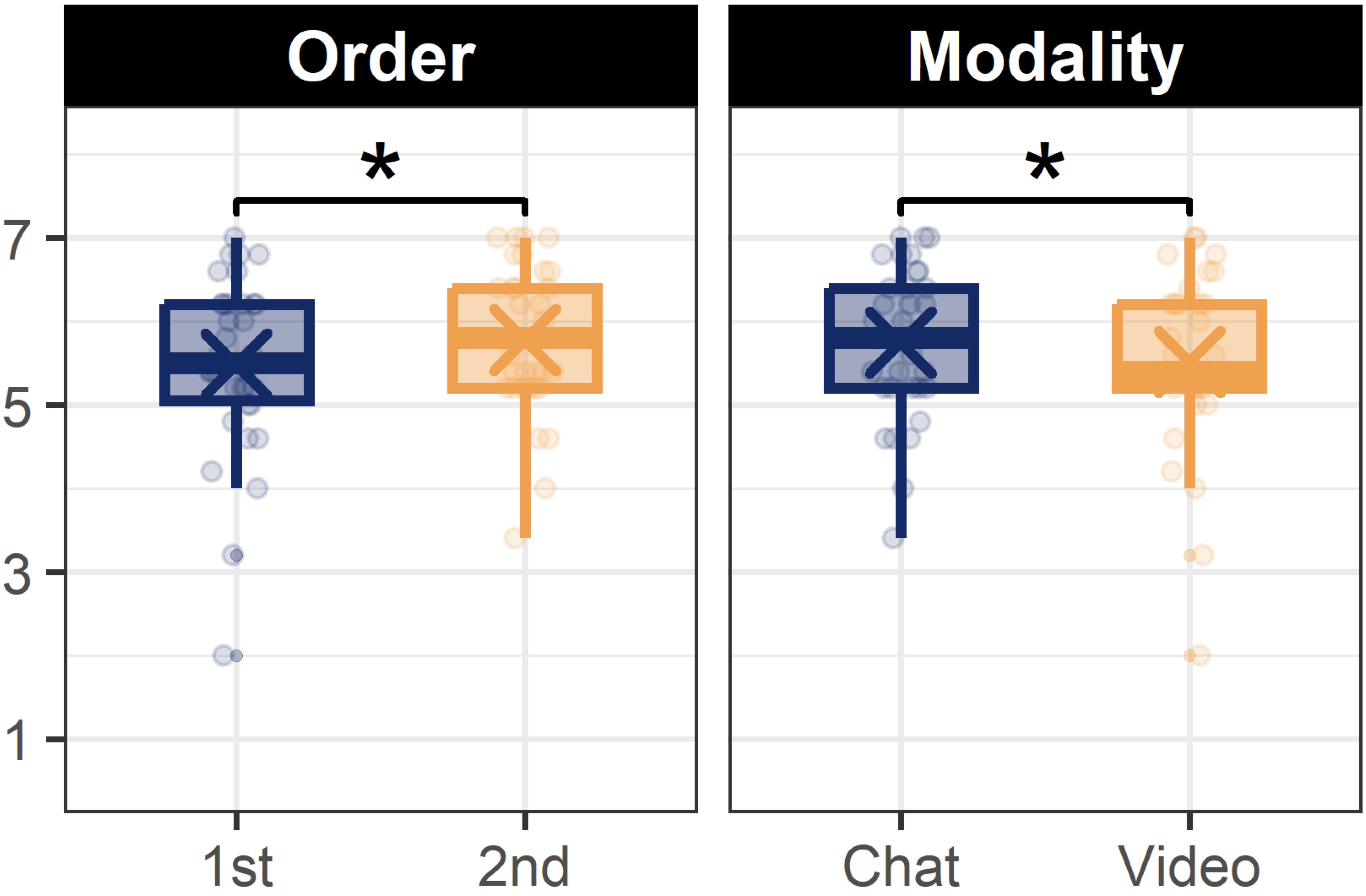}
 \caption{Order and Modality Effects on Self-Concept Clarity. Significant contrasts are shown (*$p\leq$.05).}
 \label{fig: rq3a_1}
\end{figure}

\begin{table}[t]
\centering
\caption{Pearson correlations between Self-Concept Clarity and behavioral traces across curation approaches. Values are reported as $r$ ($p$). Significant correlations ($p\leq$.05) are bolded.}
\label{tab:scc_corr}
\begin{tabular}{lcc}
\toprule
& \multicolumn{2}{c}{\textbf{Self-Concept Clarity}} \\ 
\cmidrule(lr){2-3} 
\textbf{Behavioral Trace} & \textbf{Profile-Based} & \textbf{Log-Based} \\
\midrule 
Iteration Count & 0.15 (.39) & -0.12 (.52) \\
Edit Count & 0.0055 (.98) & -0.16 (.37)\\
Time Spent & 0.12 (.51) & -0.22 (.20) \\
Words Added & 0.21 (.22) & -0.18 (.31) \\
Words Deleted & -0.098 (.58) & \textbf{-0.55 (<.001)} \\
CSI Changes & 0.021 (.91) & - \\
Comment WC & - & 0.040 (.82) \\
\bottomrule
\end{tabular}
\end{table}

For \textbf{RQ3a}, we analyzed how curation approaches are related to self-concept clarity. We built a linear mixed-effects model predicting self-concept clarity using condition, order of condition, and modality as fixed effects and participant as random effect (Figure \ref{fig: rq3a_1}). Profile-based curation and chat modality are set as reference levels. Condition non-significantly predicted self-concept clarity (b=0.094, SE=0.12, $p$=.45). Participant's sense of self-concept clarity was higher in the later condition (b=0.31, SE=0.12, $p$=.019), and those who curated through a video hypothetical scenario, compared to doing so through a chat scenario, reported lower self-concept clarity (b=-0.25, SE=0.12, $p$=.050).

To understand how behavioral traces are related to self-concept clarity (\textbf{\textbf{RQ3b}}), we again computed per-condition Pearson correlations, with $\alpha$=.05, and report our results in Table \ref{tab:scc_corr}. Participants who deleted more words from their generated interaction logs during log-based curation tended to report lower levels of self-concept clarity ($r$=-0.55, $p$<.001). No other correlation reached statistical significance ($p$s>.05).

\section{Discussion}
\subsection{Approaches to Curating Mimetic Agents}
\subsubsection{Increasing Alignment through Agent Curation}
Curation approaches differentially influenced agent perception (\textbf{RQ1}). Both approaches significantly increased perceived speech accuracy, with participants perceiving higher speech accuracy and alignment after log-based curation compared to profile-based curation. 
One explanation, reflected in the qualitative responses, is that log-based curation grounds feedback in concrete scenarios, allowing participants to revise specific outputs. Users often struggle to express preferences through abstract representations \cite{pommeranz2012}, while richer signals can emerge when users are given more expressive ways for communicating preferences \cite{schnabel2020}. Participants may have therefore found it easier to recognize and correct undesired agent behaviors through message edits than through higher-level changes to communication profiles, which is consistent with log-based curation being rated easier to use than profile-based curation (\textbf{RQ1b}). Given that curation averaged just over seven minutes, the alignment finding could also reflect how quickly the agent can alter its behaviors in the right direction, rather than their ceiling. Indeed, participants perceived profile-based curation as more time-consuming; P3 noted that their profile-based agent could have performed better \textit{“if I had more time to tune it,”} while P30 reflected that \textit{“I would need to commit a great deal of time for it to sound like me given that there were so many settings.”} Finally, while log-based curation let users judge the agent through its behavior, profile-based curation required engaging with abstract representations of their communication style, potentially drawing attention to the limitations in how the system reduced their communication behaviors into predefined dimensions \cite{eiband2018}. Because exposing users to a system's inner workings can shape perception both positively and negatively \cite{kizilcec2016,lim2009}, the approaches may have differed less in their objective ability than in the representations participants used to review their agents.


\subsubsection{Beyond Alignment: Acceptance and Self-Extension}
Curation improved how much the agent sounded like participants substantially more than it improved their willingness to be represented by it: under both approaches, perceived speech accuracy rose by roughly one point more than acceptance. Although all three MAPQ dimensions are positively correlated (Table \ref{tab:mapq-correlations}), sounding like oneself thus appears insufficient on its own for acceptance. Indeed, prior work found that adoption and trust are influenced by factors beyond system performance \cite{venkatesh2003,williams2015}, and incorporating an artifact as part of the self requires pathways extending beyond functional resemblance \cite{belk2016, belk1989}. 

Self-extension presents a more mixed picture. The approaches did not differ on the MAPQ self-extension dimension, yet a single self-extension item not retained in the MAPQ increased after log-based curation. Because our curation approaches were designed around routes to self-extension \cite{belk1988,belk2016,belk1989}, this suggests curation may begin to engage these routes without reliably establishing self-extension. It is also likely that self-extension is difficult to influence through brief periods of curating and interacting with mimetic agents, and may instead emerge over longer time horizons and psychological processes extending beyond behavioral alignment.

\subsection{Behavioral Traces and their Links to Agent Perception and Self-Concept Clarity}

Behavioral traces were associated with agent perceptions, and these relationships differed by curation approaches (\textbf{RQ2c}). Words deleted were negatively associated with acceptance and alignment under both approaches, though only significantly in profile-based curation. An explanation is that deletions reflected qualitatively different forms of dissatisfaction across approaches. In profile-based curation, edits were made to communication traits and profile summaries intended to represent a user, which may have reflected broader disagreement with how the system characterized a user, thereby reducing alignment and acceptance. Conversely, deletions in log-based curation were anchored to specific generated messages and may have been considered as contextualized corrections to individual outputs rather than fundamental critiques of the agent as a whole. Unlike prior work linking deletion to productive refinement \cite{han2025, wang2026b}, deletion in our context likely signaled frustration and misalignment.

Words deleted were negatively associated with self-concept clarity in log-based curation (\textbf{RQ3b}). One interpretation is that participants with lower self-concept clarity are less certain about whether generated messages accurately represented them, leading them to delete more whenever a message conflicted with their uncertain self-concept. Conversely, deletion behaviors may have influenced self-concept clarity. Through deletion, participants explicitly marked out aspects of representations they viewed as inaccurate. Repeatedly rejecting representations of their digital selves may have foregrounded the difficulty of defining a singular, stable account of one's communication profile, lowering self-concept clarity. Notably, this relationship emerged only in log-based curation. We posit that log-based curation may have focused the user's attention more on whether specific phrases accurately reflected how they would communicate compared to profile-based. For individuals with lower self-concept clarity, making these judgments may have been more challenging, resulting in more frequent deletions when the messages did not align with their expectations.

\subsection{Hypothetical Scenario Characteristics and Self-Concept Clarity}
Curation approaches were not linked to self-concept clarity, though participants reported higher self-concept clarity after reviewing chat over video transcripts, and reported greater clarity in the second condition compared to the first (\textbf{RQ3a}). For the modality effect, participants may have found chat interactions easier to reflect upon than video interactions. While both presented textual records of communication, video transcripts capture only part of the social interaction and omit many non-verbal cues during video-conferencing \cite{fauville2023,carmichael2023}. Consequently, participants may have faced greater difficulty forming judgments in the video modality and relating generated logs to how they communicate. In contrast, chat logs provide a more complete record, potentially supporting more coherent self-reflection and higher self-concept clarity. This interpretation is consistent with the argument that computer-mediated communication foregrounds message construction and impression management \cite{walther2007}. By making social exchanges more wholly auditable, chat logs may have provided participants with a clearer basis for reasoning about their communication behaviors and forming coherent self-beliefs compared to video transcripts.

The higher self-concept clarity in the second condition compared to the first could reflect a cumulative effect of engaging with mimetic agents. During curation, participants spent substantial time evaluating, revising, and reflecting on representations of their communication style, which may have strengthened their understanding of how they communicate. This interpretation aligns with evidence that links the amount of reflection to self-concept change \cite{brotzeller2026}. Alternatively, it is possible that, over time, participants developed a clearer strategy for evaluating their communication behaviors and self-concept. Higher self-concept clarity in the second condition could have stemmed less from interacting with the agents and more from increased study familiarity.

\subsection{Design and Ethical Implications of Building and Deploying Mimetic Agent}
\subsubsection{Practical Feasibility and Social Consequences of Delegating Interpersonal Communication}
Our work surfaces several considerations. The first is \textit{when} agents should be deployed. We argue that this is not simply a question of whether an agent can appropriately handle a particular interaction, but whether it \textit{should}. 
In answering \textbf{RQ2b}, participants were least comfortable deploying agents in conflict resolution and psychological safety scenarios, while situations involving role clarity and process alignment were viewed more favorably. Scenarios involving upward self-advocacy and workplace recognition were also less preferred. These findings emphasize that social situations are not merely exchanges of information, but are often opportunities to demonstrate accountability and form meaningful connections. Delegating these interactions may feel inappropriate regardless of how effective and aligned the agent's message, since personally representing oneself may matter as much as the message itself. Practitioners should carefully distinguish between interactions where the primary goal is informational and those where personal representation is itself an essential part of the interaction.

Finally, rather than assuming that mimetic agents should be deployed wherever they can perform adequately, practitioners should evaluate whether it is socially, ethically, and contextually appropriate. Our scenario-based evaluation pipeline offers one solution for doing so. Though we leveraged hypothetical scenarios for experimental control and to avoid risks in premature deployments, curation grounded in everyday interactions can help refine the delivered responses in those scenarios and improve the agent for subsequent interactions.

\subsubsection{Navigating Transparency and Deception in Mimetic Systems}
\label{sec: discussion transparency}
Beyond questions of \emph{when} to deploy mimetic agents is \textit{how} they should be deployed. A recurring concern for users was transparency. When one participant modified their agent to identify itself as ``[Name] Bot'' before interacting with others, they signaled a preference for disclosing their use of mimetic agent. This concern surfaced repeatedly, as several participants expressed discomfort with agents communicating on their behalf without oversight or disclosure. These reactions highlight an inherent tension in mimetic systems: mimetic agents can authentically represent users, yet this capability also introduces ambiguity regarding \emph{who} is participating.

The goal of mimetic agents should not be complete automation of social interaction. Rather, they should be viewed as tools whose benefits must be weighed against the risks of deception, misrepresentation, and loss of personal agency \cite{lee2023}. Indeed, curation raised perceived speech accuracy far more than acceptance, suggesting that a more accurate agent is not necessarily one users are more willing to deploy. This raises a broader question: should mimetic systems replicate users' communication styles as faithfully as possible, or would it be sometimes preferable to adopt a neutral and standardized communication style? We believe MAPQ is a starting point for answering this question, capturing both how well mimetic agents represent users and how users feel about these representations.

Mimetic agents also raise a consent problem that our study design only partially addresses. An agent that learns how a person communicates necessarily learns from how others communicated with them; colleagues' messages shape the inferred profile even though those colleagues never agreed to contribute to someone else's digital representation. This problem scales with deployment: a deployed agent would draw on and act toward people who may not know it exists. Future systems should consider strategies such as anonymizing counterpart turns, opt-out policies, and disclosure norms for agent-mediated messages.

\subsubsection{Beyond Delegating Mimetic Agents to Social Interactions}
Our work points toward applications of mimetic agents beyond autonomous communication. One direction is using agents as tools for self-reflection \cite{pataranutaporn2024, shang2026}. By distilling social behaviors into communication profiles and interaction logs, these systems allow users to inspect, question, and refine self-representations. Mimetic agents may function as digital mirrors through which individuals gain insight into how they present themselves to others. Mimetic agents may also enable new forms of preparation for social interactions. Individuals could interact with virtual representations of colleagues, allowing them to anticipate reactions and rehearse communication strategies. Unlike fully autonomous deployments, such uses preserve humans as the central role in interactions. Another application is using mimetic agents to sustain conversations when users are temporarily unavailable. Agents could help maintain continuity and responsiveness while deferring, rather than replacing, synchronous social interactions. Such systems should keep users in the loop, letting them review messages sent on their behalf and follow up directly, which retains many benefits of mimetic agents while reducing concerns around deception, accountability, and replacement of meaningful interactions.

\subsubsection{Takeaways for Researchers and Practitioners}
The present work shifts the evaluation of mimetic agents from preference to whether the represented person accepts it, finds it aligned, and considers their identity extended through it. Because both curation approaches improved perceived speech accuracy significantly more than acceptance, evaluating agents on output quality alone may overestimate their readiness for deployment. Researchers can use MAPQ to begin describing these dimensions (see Appendix). As MAPQ was derived from a single exploratory sample, researchers adapting it should assess reliability and test its structure through confirmatory factor analysis. 

We next outline guidelines for developing curation pipelines. First, systems should prioritize log-based feedback, as it was easier to use and yielded higher alignment than direct profile edits. Second, explicit profile editing can complement this feedback by offering the interpretability and generalizability that participants valued. In such systems, deletions from an agent's profile may offer a signal of misrepresentation, given their negative association with acceptance and alignment in our exploratory analyses. Third, the degree of agent delegation should vary based on situation type: autonomous replies may suit bounded information-based exchanges, while conflict and self-advocacy scenarios likely warrant greater user involvement in drafting and reviewing responses. 

\section{Limitations and Future Work}
This work has several limitations. Perception outcomes were self-reported shortly after curation, so our results may reflect exposure or demand effects; future work should include a no-curation control and objectively assess whether agents became more similar to participants' communication. Interaction logs were also generated in a single model call, so findings should be validated in unfolding, turn-by-turn conversations. Further, MAPQ is an exploratory instrument constructed from a single sample, our behavioral correlations were not corrected for multiple comparisons, and open-ended responses were coded by a single author; researchers should validate MAPQ through confirmatory factor analysis with independent samples and examine whether the qualitative themes we identified replicate. Our participants were knowledge workers with high AI literacy at one organization, and we did not examine the perspectives of colleagues who would interact with mimetic agents. Scholars should therefore examine whether our findings generalize to populations and settings beyond the workplace and how recipients perceive agent-generated messages. Finally, work can evaluate interfaces combining both curation approaches (e.g., message-level edits whose inferred changes are visible through the profile) and examine how perceptions develop over time.

\section{Conclusions}
Mimetic agents introduce a vision of human-AI interaction where AI no longer works alongside us as tools, but as representations that act on our behalf. Our findings show that making such an agent sound like its user and making users willing to be represented by it are distinct: curation substantially improved perceived accuracy, yet acceptance increased far less under either curation approach. Willingness also depended on the situation; participants readily delegated coordination, but resisted delegating conflict and self-advocacy. An agent may deliver the right message in the right voice and still not be one we let speak for us. Designing mimetic agents that enrich rather than replace social interaction therefore means attending not only to how well they resemble us, but to when we want them to represent us at all.

\section*{Acknowledgments}
We thank the Future Experiences team at Microsoft for their feedback. We also thank Ale Lozano, Frank Bu, Longjie Guo, Max Rokuss, Patrick Lee, Sascha Schmidhuber, and Yifei Cheng for helpful discussions and for inspiring the hypothetical scenarios.

\bibliographystyle{ACM-Reference-Format}
\bibliography{references}
\end{document}